\documentclass[aps,prl,reprint,amsmath,amssymb,superscriptaddress,floatfix]{revtex4-2}

\usepackage[T1]{fontenc}
\usepackage{amsthm}
\usepackage{amssymb}
\usepackage{mathtools}
\usepackage{braket}
\usepackage{graphicx}
\usepackage{bm}
\usepackage{booktabs}
\usepackage{placeins}
\usepackage{xcolor}
\usepackage[colorlinks=true,linkcolor=blue!60!black,citecolor=blue!60!black,urlcolor=blue!60!black]{hyperref}

\theoremstyle{plain}
\newtheorem{theorem}{Theorem}
\newtheorem{proposition}{Proposition}

\newtheorem{corollary}{Corollary}
\theoremstyle{remark}

\newcommand{\mc}[1]{\mathcal{#1}}
\newcommand{\nbar}{\bar{n}}
\newcommand{\defeq}{\vcentcolon=}

\begin{document}

\title{Irreversible Entanglement Loss from Bell Twirling in Bosonic Channels}

\author{Tingyong Zhao}
\affiliation{State Key Laboratory of Photonics and Communications, Center of Quantum Sensing and Information Processing, Shanghai Jiao Tong University, Shanghai 200240, China}

\author{Tao Wang}
 \email{tonystar@sjtu.edu.cn}
\affiliation{State Key Laboratory of Photonics and Communications, Center of Quantum Sensing and Information Processing, Shanghai Jiao Tong University, Shanghai 200240, China}
\affiliation{Shanghai Research Center for Quantum Sciences, Shanghai 201315, China}
\affiliation{Hefei National Laboratory, Hefei 230088, China}

\author{Yankai Xu}
\affiliation{State Key Laboratory of Photonics and Communications, Center of Quantum Sensing and Information Processing, Shanghai Jiao Tong University, Shanghai 200240, China}

\author{Yanyan Zeng}
\affiliation{State Key Laboratory of Photonics and Communications, Center of Quantum Sensing and Information Processing, Shanghai Jiao Tong University, Shanghai 200240, China}

\author{Peng Huang}
\affiliation{State Key Laboratory of Photonics and Communications, Center of Quantum Sensing and Information Processing, Shanghai Jiao Tong University, Shanghai 200240, China}
\affiliation{Shanghai Research Center for Quantum Sciences, Shanghai 201315, China}
\affiliation{Hefei National Laboratory, Hefei 230088, China}

\author{Guihua Zeng}
\affiliation{State Key Laboratory of Photonics and Communications, Center of Quantum Sensing and Information Processing, Shanghai Jiao Tong University, Shanghai 200240, China}
\affiliation{Shanghai Research Center for Quantum Sciences, Shanghai 201315, China}
\affiliation{Hefei National Laboratory, Hefei 230088, China}

\begin{abstract}
Bell diagonalization preserves all four Bell probabilities, yet it can cause irreversible entanglement loss. We construct one fixed coherent four-level Fock device for which immediate twirling strictly reduces distillable entanglement on every thermal-loss, thermal-amplifier, and additive Gaussian channel that is not entanglement breaking. We bound this loss directly by a Bell coherence. A separate shared probe establishes a fivefold finite-blocklength separation, and a peak photon cutoff strictly lowers two-way capacity near the quantum limit at fixed mean energy.
\end{abstract}

\maketitle

\emph{Introduction.}---A noisy entangled qubit pair is often reduced to four Bell probabilities.
Standard purification uses these probabilities~\cite{Bennett1996BBPSSW,Bennett1996Mixed,Deutsch1996,Vollbrecht2005,Hostens2006}, with higher-dimensional analogues~\cite{MiguelRamiro2018}.
Yet two states with identical Bell probabilities can carry different amounts of distillable entanglement.
Discarding the randomization key after Bell twirling can thus irreversibly reduce distillable entanglement.

This distinction matters for two-way communication over bosonic Gaussian channels~\cite{Holevo2001,Pirandola2009,Pirandola2017,Goodenough2016GEW}.
At low noise, bosonic codes~\cite{Gottesman2001GKP,Michael2016Binomial} yield high quantum rates~\cite{Noh2019GKP} and Gaussian measurements give secret-key bounds~\cite{Ortolano2026}.
Antidegradable channels have zero unassisted quantum capacity~\cite{GarciaPatron2009RCI,Caruso2006Degradability}.
Two-way protocols still distribute entanglement using photon-number projections~\cite{Mele2025}.
Recent advances include lookahead distillation~\cite{Barber2026Lookahead}, optimized optical windows with per-outcome decoding~\cite{Barber2026Thermal}, and sector-dependent hashing~\cite{BarberPirandolaBeyond2026}.
Local filters can improve Bell overlap~\cite{Verstraete2001Filtering,VV2003Teleportation}.
Yet rate gaps between specific decoders do not rule out recovery by an optimal joint decoder.

We isolate this processing-order effect by feeding identical conditional states and public flags to two comparison arms.
In arm~I, the parties apply immediate bilateral Bell twirling and discard the randomization key.
In arm~R, they retain the conditional states and may filter before any twirling.
Both arms allow arbitrary joint two-way local operations and classical communication across all flags and copies.
Arm~R reproduces the full input of arm~I's decoder while leaving a positive fraction of entangled pairs untouched.
One fixed four-level coherent Fock device therefore suffers strict entanglement loss on every non-entanglement-breaking channel.
We tighten photon-constrained bounds~\cite{Davis2018Energy,Pirandola2026Energy} and prove a capacity penalty for a finite peak cutoff.
In the finite-blocklength setting~\cite{Kaur2021Unextendibility,Mele2026Finite}, we prove a fivefold separation between the two arms.

\begin{figure*}[t]
\centering
\includegraphics[width=0.96\textwidth]{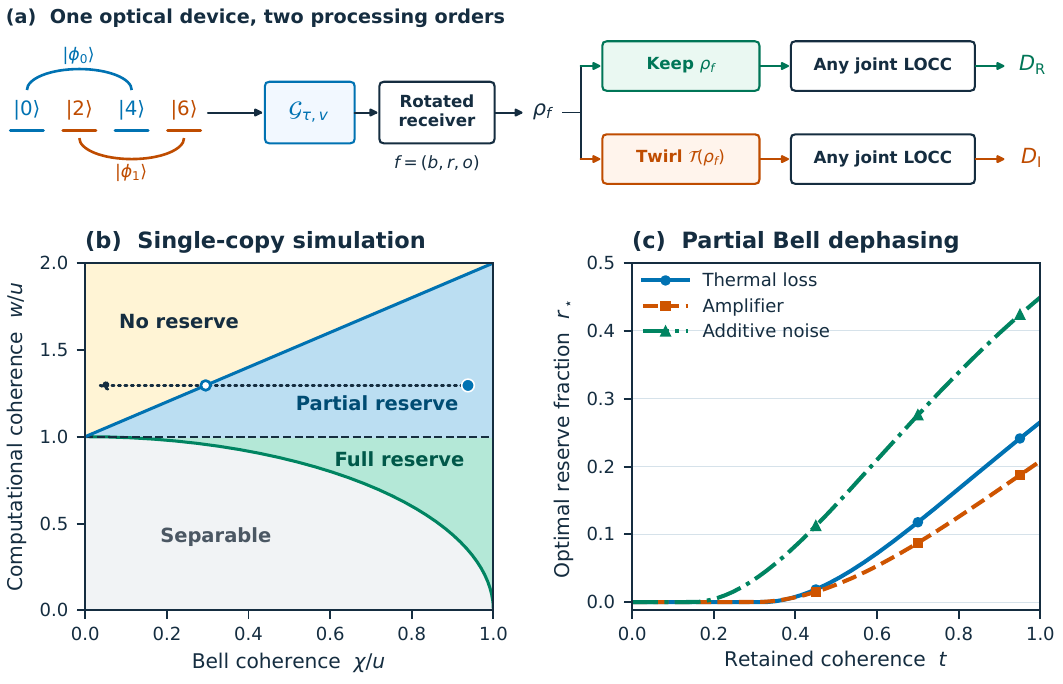}
\caption{(a) Both arms receive the same conditional states and public flags, while only the lower arm applies immediate Bell twirling and discards the randomization key. (b) On the chosen entangled block, $X=\chi/u$ and $Y=w/u$. The arc $X^2+Y^2=1$ marks the separability threshold, and the dashed line $Y=1$ marks the threshold after twirling. Above $Y=1$, a positive fraction of raw pairs can still be reserved whenever $Y<1+X$. (c) Optimal unused fraction for single-copy simulation at retained coherence $t$ on three representative outcomes.}
\label{fig:prl_protocol}
\end{figure*}

\emph{Coherent Fock encoding and measurement.}---Every phase-insensitive bosonic Gaussian channel $\Phi=\mc{G}_{\tau,v}$ decomposes into pure loss $\mc{L}_{\kappa}$ followed by quantum-limited amplification $\mc{G}_{y}$, where $\kappa=\tau/(1+v)$ and $y=1+v$~\cite{Ivan2011Kraus,Mele2025}.
Thermal loss has $\tau=\eta\in(0,1]$ and $v=(1-\eta)\nbar$.
Thermal amplification has $\tau=G>1$ and $v=(G-1)(\nbar+1)$, while additive Gaussian noise has $\tau=1$ and $v=\xi>0$.
Channels with $v\ge\tau$ are entanglement breaking.
The antidegradable, non-entanglement-breaking region is $\tau-1/2\le v<\tau$~\cite{Lami2019Extendibility}.

Alice prepares a bipartite entangled state whose optical mode occupies four equally spaced Fock levels $n_k=n_0+kd$ for $k\in\{0,1,2,3\}$:
\begin{equation}\label{eq:source}
\ket{\Psi}=\sqrt{x}\ket{0}_A\ket{\phi_0}_B+\sqrt{1-x}\ket{1}_A\ket{\phi_1}_B,
\end{equation}
where $\ket{\phi_0}=\cos\alpha\ket{n_0}+\sin\alpha\ket{n_2}$ and $\ket{\phi_1}=\cos\beta\ket{n_1}+\sin\beta\ket{n_3}$.
Inspired by binomial codes~\cite{Michael2016Binomial}, we vary the two mixing angles independently.
All occupied Fock levels obey the peak limit $P$ and mean photon budget $\langle\hat{n}\rangle\le N_s$.
Bob partitions the received Fock space into disjoint bands $b$ and remainders $r\in\{0,\dots,d-1\}$.
Within each parity pair $\{m_0+id,m_0+(i+2)d\}$, he applies a local rotation $R(\theta_{b,r}^{(i)})$ via $V_f=\sum_{i,h=0}^1 R(\theta_{b,r}^{(i)})_{oh}\ket{i}\bra{m_0+(i+2h)d}$ to output a public flag $f=(b,r,o)$.
The outcome $o\in\{0,1\}$ selects one of two rotated subspaces without reading out the logical qubit.

Amplitudes with the same loss-and-addition event $(l,t)$ interfere coherently inside each flag~\cite{Ivan2011Kraus}, whereas distinct events add incoherently.
Each flag outputs an unnormalized state $\omega_f=p_f\rho_f$ with probability $p_f=\operatorname{Tr}\omega_f$.
Outcomes outside the receiver windows form a separable erasure branch of probability $p_{\mathrm{fail}}=1-\sum_f p_f$.
Because $k-i$ has fixed parity for each $(l,t)$, every $\omega_f$ is a real X state:
\begin{equation}\label{eq:xstate}
\omega_f=\begin{pmatrix}A&0&0&\rho_{03}\\0&B&\rho_{12}&0\\0&\rho_{12}&D&0\\\rho_{03}&0&0&E\end{pmatrix}.
\end{equation}
Write the normalized state $\rho_f$ with computational-basis populations $(a,b,c,e)$ and coherences $w,z$.
Two distinct coherences enter our protocol.
Transmitter Fock-amplitude interference shapes $\rho_f$ before either arm acts.
Receiver Bell twirling preserves $w$ and $z$ inside the four Bell probabilities, but erases the two Bell-basis off-diagonal elements $(a-e)/2$ and $(b-c)/2$.
Our asymptotic protocol twirls every flag and selects the highest yield among recurrence-hashing (RH), lookahead (LA), and adaptive parity-check (AP) distillation~\cite{SMguide}:
\begin{equation}\label{eq:rate_bound}
R_3(\Theta)=\sum_f p_f\max_{s\in\{\mathrm{RH},\mathrm{LA},\mathrm{AP}\}} Y_f^{(s)}\le Q_2(\Phi;N_s,P).
\end{equation}

\emph{Irreversible loss from Bell diagonalization.}---Let $\Omega$ denote the classical-quantum ensemble of all conditional states and public flags, including erasures.
Write $D_{\mathrm{R}}=D(\Omega)$ and $D_{\mathrm{I}}=D(\mc{T}\Omega)$, where $\mc{T}$ applies bilateral Bell twirling to the qubit pairs and discards the randomization key.
Both quantities allow arbitrary joint two-way distillation across flags and copies without preshared entanglement.

\begin{theorem}\label{thm:fixed_four}
One fixed coherent four-level optical device satisfies $D_{\mathrm{R}}>D_{\mathrm{I}}$ for every physical channel $\mc{G}_{\tau,v}$ with $v<\tau$.
Both yields vanish for $v\ge\tau$.
\end{theorem}

We construct this device on the four Fock levels $\{0,2,4,6\}$ with $\ket{\phi_0}\propto\ket{0}+\sqrt{24}A\ket{4}$ and $\ket{\phi_1}\propto(a^\dagger)^2\ket{\phi_0}$.
The choice $A=\delta=10^{-2}$ with relative weight $\lambda=1/8$ yields peak photon number $6$ and mean occupancy below $0.08$.
Bob's first rotated subspace obeys the same $(a^\dagger)^2$ relation, which fixes the receiver angles~\cite{SMguide}.

To quantify the loss, apply local Bell permutations so that $w\ge 0$, $b\ge c$, and $w^2>bc$.
Define $u=(b+c)/2$ and $\chi=(b-c)/2=|\langle\Psi^+|\rho_f|\Psi^-\rangle|$.
The partial transpose has a negative block determinant when $w^2>u^2-\chi^2$, so the pair is distillable~\cite{Horodecki1997Distill}.
After twirling, entanglement requires $w>u$~\cite{Vedral1997Bell,Vedral1998} [Fig.~\ref{fig:prl_protocol}(b)].
When $w\le u$, arm~R can prepare the separable twirled output locally and keep the full raw pair ($r_f=1$).
For $u<w<u+\chi$, we combine local filtering~\cite{Verstraete2001Filtering} with separable replacement to reproduce the exact twirled state while reserving a fraction
\begin{equation}\label{eq:reserve_frac}
r_f=\frac{(u+\chi-w)^2}{w^2-u^2+\chi^2}
\end{equation}
of the raw copies~\cite{SMguide}.
Arm~I's decoder receives its complete joint input, while independent distillation of the unused pairs yields
\begin{equation}\label{eq:reserve_gap}
D_{\mathrm{R}}-D_{\mathrm{I}}\ge \sum_f p_f r_f \ell_f,
\end{equation}
where $\ell_f$ is the achievable conditional yield including local success costs.
This bound requires no additivity assumption on $D$.

Both flags $(0,0,0)$ and $(1,1,1)$ obey $w_j^2>b_jc_j$ whenever $0<v<\tau$.
Exact polynomial division yields $(b_0/w_0)(c_{13}/w_{13})>1$, ensuring a positive reserve on at least one flag~\cite{SMguide}.
At pure loss $v=0$, the low flag gives an analytic separation on $0<\tau\le 3/25$.
Interval bounds on reverse hashing~\cite{DevetakWinter2005Hashing} minus the flagged Bell relative entropy bound then verify a strict gap on $3/25\le\tau\le 1$~\cite{SMguide}.
A partial Bell twirl with retention factor $t$ preserves all Bell probabilities and scales $\chi$ to $t\chi$.
Outcomes still entangled after twirling can reserve over a quarter of the raw pairs at $t=1$ [Fig.~\ref{fig:prl_protocol}(c)].

\emph{Capacity and finite-blocklength consequences.}---For any feasible device $\Theta$ on a nonidentity, non-entanglement-breaking channel, our asymptotic quantities obey
\begin{equation}\label{eq:coh_chain}
R_3(\Theta)\le D_{\mathrm{I}}(\Theta)\le D_{\mathrm{R}}(\Theta)\le Q_2(\Phi;N_s,P)\le U_P.
\end{equation}
Theorem~\ref{thm:fixed_four} separates the middle two quantities for a fixed device.
We next bound general adaptive two-way protocols with arbitrary quantum memories.
Every channel input lies in $\{0,\dots,P\}$, and the unconditional mean photon number obeys $\bar{x}\le N_s$.

\begin{proposition}[Joint mean and peak capacity bound]\label{prop:joint_bound}
Suppose $\Phi=\mc{G}_{\tau,v}$ is neither the identity nor entanglement breaking, with finite $N_s>0$ and integer $P\ge 1$.
Every adaptive two-way protocol obeying peak support $P$ and mean photon number $N_s$ satisfies
\begin{equation}\label{eq:joint_upper_strict}
Q_2(\Phi;N_s,P)\le U_P < \min\{F(N_s),\,H_P(N_s)\}.
\end{equation}
Here $F(N_s)$ is the mean-constrained relative entropy bound~\cite{Pirandola2026Energy}, and $H_P(N_s)$ is the maximum Shannon entropy on $\{0,\dots,P\}$ with mean at most $N_s$.
\end{proposition}

\begin{figure*}[t]
\centering
\includegraphics[width=\textwidth]{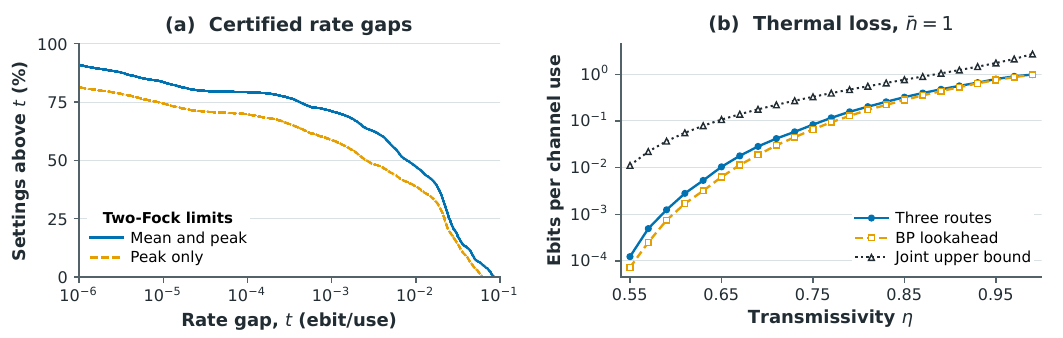}
\caption{(a) Fraction of samples with $L-U_{\mathrm{2F}}>t$ under identical sorted DEJMPS recurrence and two-copy VV hashing. At $t=0$ (off scale), $97.3\%$ pass with both constraints and $87.7\%$ when only the two-Fock mean limit is lifted. (b) Thermal loss at $\bar n=1$. Our $R_3$ and $U_{10}^{\mathrm{plot}}$ use $N_s=3.2$ and $P=10$. BP selects between recurrence-hashing and lookahead per outcome under its original constraints~\cite{Barber2026Thermal}.}
\label{fig:prl_front}
\end{figure*}

A finite output histogram comparison against the entanglement-breaking channel $\Psi=\mc{G}_{r,r}$ yields $U_F<F(N_s)$.
We apply a vacuum test to the environment in the squashed entanglement converse~\cite{Davis2018Energy} to obtain $U_H<H_P(N_s)$ independently.
Proposition~\ref{prop:joint_bound} strictly tightens the capacity upper bound across noisy channels, as shown in Fig.~\ref{fig:prl_front}(b) and Table~\ref{tab:rates}.
Near the quantum-limited endpoint, it also implies a strict drop in the two-way capacity itself.

\begin{corollary}\label{cor:peak_cost}
Fix $\tau>0$, finite $N_s>0$, and integer $1\le P<\infty$, and set $v_0=\max\{0,\tau-1\}$.
There exists $\delta>0$ such that throughout $v_0\le v\le v_0+\delta$,
\begin{equation}\label{eq:peak_cost}
Q_2(\mc{G}_{\tau,v};N_s,P)<Q_2(\mc{G}_{\tau,v};N_s).
\end{equation}
\end{corollary}

At $v_0$, reverse hashing of a two-mode squeezed vacuum~\cite{Pirandola2009,GarciaPatron2009RCI} attains the mean-only two-way capacity of the pure-loss channel~\cite{PirandolaEndpoints2026}.
For the quantum-limited amplifier, forward hashing attains the corresponding capacity~\cite{PirandolaEndpoints2026}.
The joint bound is lower, using $H_P(N_s)$ at the identity.
Continuity and local noise simulation extend this strict gap to $[v_0,v_0+\delta]$~\cite{SMguide}.
This corollary compares admissible channel inputs rather than receiver processing orders.

\begin{figure}[t]
\centering
\includegraphics[width=\columnwidth]{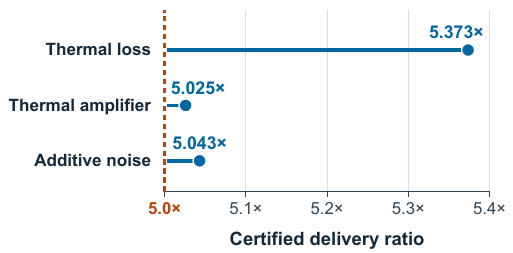}
\caption{Guaranteed Bell pair delivery at $N=10^8$ and $\varepsilon=10^{-3}$. Each point shows $L_{\mathrm{R}}/U_{\mathrm{I}}$, the guarantee after local filtering divided by the upper bound after immediate Bell diagonalization on the same $\{0,1\}$ probe. All three closed regions exceed the fivefold threshold. Table~\ref{tab:em_fivefold} lists the regions and counts.}
\label{fig:prl_five}
\end{figure}

The processing-order penalty also persists at finite blocklength. Here Alice and Bob share no prior entanglement and fix an integer target of $m$ Bell pairs before transmission.
Any abort incurs unit infidelity, and the unconditional overlap with $(\Phi^+)^{\otimes m}$ must reach at least $1-\varepsilon$ with $\varepsilon=10^{-3}$.
In each of three closed antidegradable regions listed in Table~\ref{tab:em_fivefold}, both arms share a single-photon probe on $\{0,1\}$.
A constructive filtered stabilizer protocol on arm~R then outperforms every joint two-way decoder on arm~I via
\begin{equation}\label{eq:fivefold_chain}
\begin{aligned}0 &< L_{\mathrm{I}}(N) \le M_{\mathrm{I}}(N,\varepsilon;\Theta) \le U_{\mathrm{I}}(N)\\ &< \frac{L_{\mathrm{R}}(N)}{5} \le \frac{M_{\mathrm{R}}(N,\varepsilon;\Theta)}{5}\end{aligned}
\end{equation}
for every integer $N\ge 10^8$ [Fig.~\ref{fig:prl_five}].
This fivefold margin survives even when arm~I retains small residual Bell-basis coherences~\cite{SMguide}.
The comparison isolates receiver processing order on a fixed probe rather than benchmarking against prior protocols or $Q_2$.

Separately, dedicated devices deliver positive finite-blocklength targets across the antidegradable regime without entanglement breaking.
Coverage reaches $88.0\%$ at $N=10^7$ and $92.8\%$ at $N=10^8$~\cite{SMguide}.
Without preshared entanglement, classical messages from Alice to Bob alone limit the unconditional single-pair overlap to $3/4$~\cite{Kaur2021Unextendibility}.

\begin{table*}[t]
\caption{Asymptotic rates and joint upper bounds in ebit/use, and guaranteed Bell pairs at $\varepsilon=10^{-3}$ for separately optimized finite-blocklength devices. Our results use $N_s=3.2$ and $P=10$. The BP benchmark retains its original optical settings and selects the better of two routes per outcome~\cite{Barber2026Thermal}.}
\label{tab:rates}
\begin{ruledtabular}
\begin{tabular}{lccccc}
 & \multicolumn{3}{c}{Asymptotic bounds (ebit/use)} & \multicolumn{2}{c}{Finite targets ($\varepsilon=10^{-3}$)} \\
\cline{2-4}\cline{5-6}
Channel & BP & $R_3$ & $U_{10}^{\mathrm{plot}}$ & $m(10^7)$ & $m(10^8)$ \\
\colrule
Thermal loss ($\eta=0.73$, $\bar n=1$) & $0.0447$ & $0.0583$ & $0.2709$ & $570\,451$ & $5\,753\,574$ \\
Thermal amplifier ($G=1.058$, $\bar n=10$) & $0.0106$ & $0.0161$ & $0.1305$ & $142\,222$ & $1\,447\,203$ \\
Additive noise ($\xi=0.58$) & $0.0121$ & $0.0184$ & $0.1399$ & $158\,342$ & $1\,608\,546$ \\
\end{tabular}
\end{ruledtabular}
\end{table*}

\emph{Numerical demonstrations.}---The numerical benchmarks below use $N_s=3.2$ and $P=10$.
We first test the processing-order loss directly on a rate-selected optical configuration at $(\eta,\nbar)=(0.8,0.1)$.
Reverse hashing on two raw flags exceeds $0.6377\text{ ebit/use}$, whereas the flagged Bell relative entropy bound caps every joint decoder after immediate twirling below $0.617\text{ ebit/use}$.
On this identical device, immediate Bell diagonalization therefore causes an irreversible loss above $0.020\text{ ebit/use}$~\cite{SMguide}.

Across all $136$ benchmark channels, the simulation criterion directly verifies $D_{\mathrm{R}}>D_{\mathrm{I}}$ on $104$ channels.
On each of the remaining $32$ channels, shifting one shared receiver angle by at most $0.2\text{ rad}$ in both arms with the source fixed produces a separate witness~\cite{SMguide}.
Randomizing the common sign of the upper two source amplitudes removes their interference with the lower pair at fixed photon populations.
With AP depth capped at six in both runs, the mean rate falls from $0.2434$ to $0.1235\text{ ebit/use}$~\cite{SMguide}.

Figure~\ref{fig:prl_front}(a) compares one coherent device per channel with all single-window two-Fock devices under identical distillation.
Of $8{,}326$ samples, $97.3\%$ satisfy $L>U_{\mathrm{2F,joint}}$ and $87.7\%$ satisfy $L>U_{\mathrm{2F,peak}}$ when the two-Fock mean limit is lifted~\cite{SMguide}.
Across $136$ benchmarks [Fig.~\ref{fig:prl_front}(b) and Table~\ref{tab:rates}], the mean $R_3$ exceeds the Barber--Pirandola (BP) mean~\cite{Barber2026Thermal} at BP's original settings by $8.0\%$.
Our rate beats all three matched-budget controls on $52.9\%$ of samples.
At fixed optics, dropping AP or requiring one route per channel changes the mean by less than $0.4\%$.
Paired searches favor joint source and receiver optimization over unrotated controls~\cite{SMguide}.

\begin{acknowledgments}
This work is supported by National Natural Science Foundation of China [Grant No.~62571316, 61971276], Quantum Science and Technology-National Science and Technology Major Project (Grant No.~2021ZD0300703), Shanghai Municipal Science and Technology Major Project (Grant No.~2019SHZDZX01), Natural Science Foundation of Shanghai (Grant No.~25ZR1402251), and Cultivation Project of Shanghai Research Center for Quantum Sciences (Grant No.~LZPY2024).

Under the authors' direction, OpenAI's ChatGPT(GPT-6.3 Astra) and Google's Gemini(gemini-4-neon) were used to assist in developing and checking candidate mathematical derivations and proofs, and improving the manuscript's presentation. The authors independently verified the AI-assisted mathematical content, revised it where necessary, and take full responsibility for the accuracy and scientific content of the work.
\end{acknowledgments}

\bibliography{refs,Author_tools/sm_entry}

\section*{End Matter}

\emph{Joint capacity bound and optical comparison.}---We outline the proof of Proposition~\ref{prop:joint_bound} and the two-Fock comparison~\cite{SMguide}.
Consider an $n$-use adaptive protocol whose $j$th input has unconditional photon-number distribution $p_j$ on $\{0,\dots,P\}$.
Its average distribution $\bar{p}=n^{-1}\sum_{j=1}^n p_j$ has mean $\bar{x}\le N_s$.
Run $s$ parallel copies synchronized by round $j$.
In forward chronological order, Alice tests whether the empirical frequency satisfies $|\hat{p}_i-p_{j,i}|\le s^{-1/4}$ at each round and aborts to a separable state on failure.
Inserting these tests in reverse round order in a hybrid comparison bounds the total trace-norm disturbance by $o(1)$ as $s\to\infty$ via Hoeffding's inequality and gentle measurement.
Averaging the common output phase over $sP+1$ angles pinches the total input photon number $M\in[0,sP]$ by phase covariance.
Because local pinching reduces relative entropy of entanglement $E_R$ by at most $\log(sP+1)$, bounding the original output adds back at most $\log(sP+1)$.

\begin{table*}[tb]
\caption{Guaranteed fivefold separation bounds in Bell pairs at $N=10^8$ and infidelity $\varepsilon=10^{-3}$ across the three closed antidegradable regions. Each region fixes one shared single-photon probe with bias $Y$. The final column gives the margin $L_{\mathrm{R}}-5U_{\mathrm{I}}$.}
\label{tab:em_fivefold}
\begin{ruledtabular}
\begin{tabular}{llccccc}
Channel family & Closed region & $Y$ & $L_{\mathrm{I}}$ & $U_{\mathrm{I}}$ & $L_{\mathrm{R}}$ & $L_{\mathrm{R}}-5U_{\mathrm{I}}$ \\
\colrule
Thermal loss & $\eta\in[0.7275,0.7325]$, $\bar n\in[0.994,1.006]$ & $0.129$ & $11$ & $62\,998$ & $338\,522$ & $23\,532$ \\
Thermal amplifier & $G\in[1.05798,1.05802]$, $\bar n\in[9.998,10.002]$ & $0.11113$ & $1$ & $17\,669$ & $88\,802$ & $457$ \\
Additive noise & $\xi\in[0.5788,0.5812]$ & $0.11635$ & $1$ & $20\,209$ & $101\,917$ & $872$ \\
\end{tabular}
\end{ruledtabular}
\end{table*}

Fix $r=(\tau N_s+v)/(1+N_s)\in(v,\tau)$ and the entanglement-breaking channel $\Psi=\mc{G}_{r,r}$.
On the $M$-photon sector, the Choi states $J_M$ and $K_M$ of $\Phi^{\otimes s}$ and $\Psi^{\otimes s}$ share orthogonal eigenprojectors $\Pi_{kh}$ of $C_+C_-$, where $C_-=\sum_{\nu=1}^s c_\nu b_\nu$~\cite{Pirandola2026Energy}.
Passive mode-rotation invariance forces every normalized $\Pi_{kh}/d_{kh}$ to have maximally mixed reference marginal.
This realizes $\Phi_s$ and $\Psi_s$ as one controlled channel with mixing laws $\pi$ and $\kappa$.
Data processing then gives $D(\Phi_s\rho_M\|\Psi_s\sigma_M)\le D(\rho_M\|\sigma_M)+D(J_M\|K_M)$ for arbitrary memories.
Using the sector method of Ref.~\cite{Pirandola2026Energy}, we derive the fixed-$r$ limit $G_r(x)=\lim_{M/s\to x}D(J_M\|K_M)/s$, its concavity, and $G_r(N_s)=F(N_s)$ in Sec.~S4 of Ref.~\cite{SMguide}.

Take a near-optimal separable state $\sigma$ for $\rho_M$ and project Alice's share onto the intersection of the accepted frequency window and total-photon sector $M$ via $\Pi$, setting $c=\operatorname{Tr}(\Pi\sigma)$.
Data processing for the binary instrument yields
\begin{equation}\label{eq:em_cond}
D(\rho_M\|\Pi\sigma\Pi/c)-\log c\le D(\rho_M\|\sigma).
\end{equation}
Bob then pinches a $d$-bin output photon histogram $Z$, adding back at most $d\log(s+1)$, and reweights the separable output blocks to the real histogram law $P_Z$.
The chain rule subtracts $D(P_Z\|Q_Z)$.
For fixed positive weights $w_z$, define $d_i(w)=\sum_z A_{zi}\log w_z-\log\sum_z B_{zi}w_z$.
Applying the variational bound inside the frequency window gives $D(P_Z\|Q_Z)\ge s\sum_i p_{j,i}d_i(w)-o(s)$.
Concavity of $G_r$ averages across all $n$ rounds before applying $\bar{x}\le N_s$.
On any separable state, testing the joint $m$-pair target across $s$ registers obeys $\mathbb{E}_{\mathrm{sep}}z^{L_s}\le[1+(z-1)2^{-m}]^s$ for $z\ge 1$.
Taking $s\to\infty$, applying Jensen's inequality, optimizing $w$, and taking $\varepsilon\to 0$ yields $Q_2\le U_F\defeq F(N_s)-\min_{p\in\mc{P}}D(Ap\|Bp)$.

Strictness $U_F<F(N_s)$ follows from a finite histogram on counts $0,\dots,2P+1$ plus one tail bin.
With $u=1-z$, the output probability generating functions for input $i$ are
\begin{equation}\label{eq:em_pgf}
A_i(z)=\frac{[1+(v-\tau)u]^i}{(1+vu)^{i+1}},\qquad B_i(z)=(1+ru)^{-i-1}.
\end{equation}
If $Ap$ and $Bp$ agreed on those $2P+2$ counts and the tail bin, clearing denominators by $(1+vu)^{P+1}(1+ru)^{P+1}$ would yield a polynomial of degree at most $2P+1$ with a zero of order at least $2P+2$ at $z=0$.
That polynomial would vanish identically, contradicting the pole of $\sum_i p_i B_i(z)$ at $z=1+1/r$ where $\sum_i p_i A_i(z)$ is regular.
Compactness of $\mc{P}$ and lower semicontinuity of $D$ therefore guarantee $U_F<F(N_s)$.
At $P=10$, this proof uses $23$ bins, while numerical plots use $25$ bins and a tighter first-stage bound at low noise~\cite{SMguide}.

The finite input cutoff satisfies the Gibbs condition and bounds the output entropy by $g(\tau P+v)$, allowing the squashed entanglement converse~\cite{Davis2018Energy}.
Phase covariance yields $Q_2\le\max_{p\in\mc{P}}[H(p)-I(R;E)/2]$ for purification $\sum_i\sqrt{p_i}\ket{i}_R\ket{i}$.
Testing whether both environment modes remain in vacuum gives binary laws $T_i=(z_i,1-z_i)$ with $z_i=(1+v)^{-1}[\tau/(1+v)^2]^i$.
At the unique full-support entropy maximizer $q$, every feasible $p$ obeys $H(q)-H(p)\ge D(p\|q)$.
Combining this inequality with the binary environment test yields a uniform deduction $\Delta_H>0$, proving $Q_2\le U_H<H_P(N_s)$ and Eq.~\eqref{eq:joint_upper_strict}~\cite{SMguide}.

For Fig.~\ref{fig:prl_front}(a), every lower bound $L$ uses one fixed optical parameter set verified with rigorous interval arithmetic.
The single-window two-Fock upper bound $U_{\mathrm{2F}}$ covers all admissible input pairs, bounds output tails by a negative binomial coupling, and encloses sorted DEJMPS and VV entropies via interval arithmetic~\cite{SMguide}.

\emph{Finite-blocklength recursion and fivefold separation.}---In our finite-blocklength parity protocol, active flags apply optional bilateral CNOT checks, sorted recurrence, depth-$q$ parity trees with XOR pairing depth $T$, and random stabilizer decoding without preshared entanglement.
Fix R\'enyi parameter $0<\gamma\le 1$, $\alpha=1/(1+\gamma)$, $D=2^\gamma$, and $\mc{L}(u)=(\sum_i u_i^\alpha)^{1+\gamma}$.
With compression margin $a$ across $d_c=1+(T+1)(2^{q_{\max}}-1)$ stages, decoding errors cost at most $d_c 2^{-a}$.
Given $n'$ pairs remaining after the tree, random rank-$(n'-m)$ stabilizer decoding has symplectic collision probability at most $2^{m-n'}$, giving R\'enyi error factor $2^{\gamma(m-n')}\mc{L}(P)$, which exceeds $1$ when $n'<m$ and covers aborts.
Direct decoding uses $c=2^{-\gamma}\mc{L}(p)$ and $J=1$.
Parity trees start at $F_0(e)=\mc{L}(p_{e0},p_{e1})$, $B_h(0,0)=1$, and leaf cost $B_0(i,j)=\mc{L}(\{w_x(z)+w_x(\bar{z})\}_{z:z_1=0})$ for $x=0^i1^j$ with $w_x(z)=\prod_\ell p_{x_\ell z_\ell}$.
Impossible outcomes take $(C_t,f_t)=(0,1)$ and $E_0=B_{h-1}$.
Truncating incomplete length-$L$ blocks multiplies the remainder factor by $c^{L-1}$.
Each two-to-one round propagates backward via $c'=\sqrt{1-\sum_i p_i(1-c_i)}$ and $J'=c'\prod_i J_i$, using $2\lfloor n/2\rfloor\ge n-1$ to absorb odd remainders.
Root flag probabilities enter once through $W=1-\sum_f p_f(1-c_f)$ and $H=\prod_f J_f$, yielding the infidelity bound
\begin{equation}\label{eq:em_finite}
d_c 2^{-a}+2^{\gamma[m+d_c(a+1)]}\frac{W^N}{H}\le\varepsilon.
\end{equation}
If $d_c2^{-a}<\varepsilon$, we take the largest positive integer $m$ satisfying Eq.~\eqref{eq:em_finite} when one exists. Otherwise we deliver zero pairs.
This parity protocol supplies most positive targets. Alternatives include simpler trees, direct stabilizer decoding, independent flag quotas, and the identity channel case~\cite{SMguide}.
For one-way Petz decoding~\cite{CanWilde2026}, we apply the trace inequality of Ref.~\cite{Audenaert2007}.

For Fig.~\ref{fig:prl_five}, a separable reference on the four flags $j\in\{0,2,4,6\}$ gives arm~I a per-use divergence $\mu(Y)=\sum_{F_j>1/2}p_j[1-h_2(F_j)]$~\cite{Vedral1997Bell,Vedral1998}.
A separable output passes the $m$-pair test with probability at most $2^{-m}$. Binary data processing yields $M_{\mathrm{I}}\le\lfloor[N\mu(Y)+h_2(\varepsilon)]/(1-\varepsilon)\rfloor$.
On each closed subcell, rational interval arithmetic certifies a common target distribution on $j=0$ by majorization~\cite{Nielsen1999Majorization} and local Bell permutations~\cite{Dehaene2003BellPermutations}.
Table~S5 of Ref.~\cite{SMguide} gives the directed bounds $(A_{*,i},B_{*,i})$ and $\mu_*\ge\mu(Y)$.
Using $h_2(10^{-3})<0.012$, define
\begin{equation}\label{eq:em_five_bounds}
\begin{aligned}
L_i &= \max\{0,\lfloor NA_{*,i}-B_{*,i}\rfloor\},\\
U_{\mathrm{I}} &= \left\lfloor\frac{1000N\mu_*+12}{999}\right\rfloor.
\end{aligned}
\end{equation}
Both inequalities $NA_{*,\mathrm{I}}\ge B_{*,\mathrm{I}}+1$ and $N(999A_{*,\mathrm{R}}-5000\mu_*)\ge 999B_{*,\mathrm{R}}+1059$ hold at $N=10^8$ and have increasing left-hand sides, establishing Table~\ref{tab:em_fivefold} and Eq.~\eqref{eq:fivefold_chain} for every integer $N\ge 10^8$.

\end{document}


\title{Supplemental Material for: Irreversible Entanglement Loss from Bell Twirling in Bosonic Channels}

\author{Tingyong Zhao}
\affiliation{State Key Laboratory of Photonics and Communications, Center of Quantum Sensing and Information Processing, Shanghai Jiao Tong University, Shanghai 200240, China}

\author{Tao Wang}
 \email{tonystar@sjtu.edu.cn}
\affiliation{State Key Laboratory of Photonics and Communications, Center of Quantum Sensing and Information Processing, Shanghai Jiao Tong University, Shanghai 200240, China}
\affiliation{Shanghai Research Center for Quantum Sciences, Shanghai 201315, China}
\affiliation{Hefei National Laboratory, Hefei 230088, China}

\author{Yankai Xu}
\affiliation{State Key Laboratory of Photonics and Communications, Center of Quantum Sensing and Information Processing, Shanghai Jiao Tong University, Shanghai 200240, China}

\author{Yanyan Zeng}
\affiliation{State Key Laboratory of Photonics and Communications, Center of Quantum Sensing and Information Processing, Shanghai Jiao Tong University, Shanghai 200240, China}

\author{Peng Huang}
\affiliation{State Key Laboratory of Photonics and Communications, Center of Quantum Sensing and Information Processing, Shanghai Jiao Tong University, Shanghai 200240, China}
\affiliation{Shanghai Research Center for Quantum Sciences, Shanghai 201315, China}
\affiliation{Hefei National Laboratory, Hefei 230088, China}

\author{Guihua Zeng}
\affiliation{State Key Laboratory of Photonics and Communications, Center of Quantum Sensing and Information Processing, Shanghai Jiao Tong University, Shanghai 200240, China}
\affiliation{Shanghai Research Center for Quantum Sciences, Shanghai 201315, China}
\affiliation{Hefei National Laboratory, Hefei 230088, China}

\maketitle

\setcounter{figure}{0}
\setcounter{table}{0}
\setcounter{equation}{0}
\renewcommand{\thefigure}{S\arabic{figure}}
\renewcommand{\thetable}{S\arabic{table}}
\renewcommand{\theequation}{S\arabic{equation}}

\section*{S1. Optical Model and Distillation}

This section derives the optical channel model, the transmitter interference mechanism, and the asymptotic rate in Eq.~(3) of the main Letter.
We decompose each phase-insensitive Gaussian channel into pure loss $\mc{L}_{\kappa}$ followed by quantum-limited amplification $\mc{G}_{y}$~\cite{Ivan2011Kraus}.
For an input Fock state $\ket{n}$ and environment event $(l,t)$ with $0\le l\le n$, $t\ge 0$, and $0^0=1$, the Kraus amplitude is
\begin{equation}\label{eq:sm_kraus}
A_n(l,t)=\sqrt{\binom{n}{l}\kappa^{n-l}(1-\kappa)^l\binom{n-l+t}{t}\frac{(y-1)^t}{y^{n-l+t+1}}}.
\end{equation}
Each event preserves the photon-number difference $v-u$.
It maps $\ket{u}\bra{v}\to\ket{m}\bra{m+v-u}$ with transition coefficient
\begin{equation}\label{eq:sm_dyad}
D_{u,v\to m}(\kappa,y)=\sum_{l=0}^{\min(u,v)}\mathbf{1}_{t\ge 0}\,A_u(l,t)A_v(l,t),
\end{equation}
where $t=m-u+l$, $m\ge 0$, and $m+v-u\ge 0$.
Bob defines the orthogonal rotation $R(\theta)$ with rows $(\cos\theta,\sin\theta)$ and $(-\sin\theta,\cos\theta)$.
For flag $f=(b,r,o)$, he applies $V_f=\sum_{i,h=0}^1 R(\theta_{b,r}^{(i)})_{oh}\ket{i}\bra{m_0+(i+2h)d}$, obeying $\sum_f V_f^\dagger V_f\le I$.
For the $136$ asymptotic benchmarks the two bands share angles, $\theta_{b,r}^{(i)}=\theta_r^{(i)}$.

Summing the source amplitudes $s_k$ on $n_k=n_0+kd$ within each event $(l,t)$ gives
\begin{equation}\label{eq:sm_vflt}
\ket{v_{f,l,t}}=\sum_{k=0}^3 s_k A_{n_k}(l,t)\ket{k\bmod 2}_A\otimes V_f\ket{n_k-l+t}_B,
\end{equation}
and the unnormalized conditional state $\omega_f=\sum_{l,t}\ket{v_{f,l,t}}\bra{v_{f,l,t}}$.
Within each event, $k-i\equiv(m_0-n_0+l-t)/d\pmod 2$ has fixed parity.
Each $\omega_f$ is therefore a real X state with diagonals $(A,B,D,E)$ and coherences $\rho_{03}$ and $\rho_{12}$.
Its flag probability is $p_f=A+B+D+E$, its normalized state is $\rho_f=\omega_f/p_f$, and the erasure probability is $p_{\mathrm{fail}}=1-\sum_f p_f$.
Bilateral Bell twirling yields Bell weights $w_{\Phi^\pm}=(A+E\pm 2\rho_{03})/(2p_f)$ and $w_{\Psi^\pm}=(B+D\pm 2\rho_{12})/(2p_f)$.

To isolate transmitter-side Fock interference, we split $\ket{v_{f,l,t}}=L+H$ into the lower pair with $k=0,1$ and upper pair with $k=2,3$ of source levels.
The unnormalized output contains the interference cross term $LH^\dagger+HL^\dagger$.
Flipping the common sign of the upper amplitudes with probability $\zeta/2$ and discarding the sign scales the cross term by $1-\zeta$ at fixed photon populations.
We mix the unnormalized outputs, normalize each flag and reselect its distillation protocol.
Across $136$ channels with AP depth capped at six in both runs, the mean $R_3$ falls from $0.2434$ at $\zeta=0$ to $0.1235\text{ ebit/use}$ at $\zeta=1$.
This transmitter-side intervention acts on a different physical coherence than receiver-side Bell twirling.

Each flag with positive yield selects among three asymptotic distillation protocols after Bell twirling.
Write the Bell weights as $p=(a,b,c,d)$ in the order $(\Phi^+,\Phi^-,\Psi^+,\Psi^-)$.
One bilateral CNOT recurrence round~\cite{Bennett1996BBPSSW} succeeds with probability $P(p)=(a+b)^2+(c+d)^2$ and outputs $R(p)/P(p)$, where $R(p)=(a^2+b^2,2ab,c^2+d^2,2cd)$.
After $k$ rounds with success probabilities $s_i$ and terminal yield $y$, the net rate contribution per channel use is $r_{s,f}=p_f y\prod_{i=1}^k(s_i/2)$.
Ordinary hashing requires no preshared entanglement~\cite{Bennett1996Mixed}.
For breeding with positive net yield on a distillable input, seed pairs can be distilled from a sublinear number of copies and replenished in later batches~\cite{Vollbrecht2005}.

Recurrence and hashing (RH) uses the P1/P2 schedule~\cite{Mele2025} for up to $25$ rounds, stopping if $\prod_i(s_i/2)<10^{-12}$ [Algorithm~1 of Ref.~\cite{Barber2026Thermal}].
We maximize the net contribution over all tested stopping depths, including zero, using two-copy hashing (VV)~\cite{Vollbrecht2005} with yield
\begin{equation}\label{eq:sm_vv}
y_{\mathrm{VV}}=\left[1-H_4(p)+\tfrac{1}{2}r(1-r)(H_0+H_1)\right]_+,
\end{equation}
maximized over the three two-pair Bell partitions with class probabilities $(r,1-r)$ and binary entropies $(H_0,H_1)$.
For lookahead (LA) and adaptive parity checking (AP), we sort $a\ge b\ge c\ge d$ and feed $(a,d,b,c)$ into the bilateral recurrence at each DEJMPS step~\cite{Deutsch1996}.
LA uses four-pair blocks and lookahead depth three~\cite{Barber2026Lookahead,Barber2026Thermal}. We allow up to $24$ regroupings along a path, combining two identical two-pair blocks. The tree cost $C$ gives yield $[1-C/4]_+$.
For AP we implement Sec.~V of Ref.~\cite{Hostens2006} on $2^q$ pairs and search $1\le q\le8$ with priority truncation $T=10$.
With expected residual group counts $\nu_{il}^{\mathrm{end}}$ and phase-coset entropy savings $C(i,l)$, the terminal AP yield is
\begin{equation}\label{eq:sm_ap}
y_{\mathrm{AP}}=\left[1-H_4(p)+2^{-q}\sum_{i+l>0}\nu_{il}^{\mathrm{end}}C(i,l)\right]_+.
\end{equation}
All $132$ AP selections in the benchmark data use $q=8$. Of these, $130$ use the published priority order and two use a modified final allocation preserving group and slot totals.
For Werner states without recurrence, our $q=6$, $T=10$ yield turns positive near $F=0.744$. Figure~3 of Ref.~\cite{Hostens2006} reports zero yield for $F\le0.7424$ in the tested range $q=1,\ldots,6$.
Table~\ref{tab:sm1} lists the three active flags and their yields at the representative thermal-loss channel $(\eta,\nbar)=(0.73,1)$.

\begin{table*}[tbp]
\caption{Three flags with positive yield out of twelve at thermal loss $(\eta,\bar n)=(0.73,1)$ under $N_s=3.2$ and $P=10$. Each protocol column includes the flag probability and distillation overhead in ebit/use; boldface marks the selected protocol per flag.}
\label{tab:sm1}
\begin{ruledtabular}
\begin{tabular}{lcccccl}
 & & \multicolumn{3}{c}{Distillation yield (ebit/use)} & & \\
\cline{3-5}
Flag & Probability & RH & LA & AP & Selected & Parameters \\
\colrule
$(0,0,0)$ & $0.2912$ & $0.0160$ & $0.0355$ & $\mathbf{0.0357}$ & AP & $k=1,\,q=8$ \\
$(0,1,0)$ & $0.2327$ & $0.0094$ & $\mathbf{0.0205}$ & $0.0198$ & LA & $k=1$ \\
$(0,2,0)$ & $0.0909$ & $0.0009$ & $\mathbf{0.0021}$ & $0.0019$ & LA & $k=2$ \\
\end{tabular}
\end{ruledtabular}
\end{table*}

\section*{S2. Asymptotic Benchmarks}

\begin{figure*}[tbp]
\centering
\includegraphics[width=1\textwidth]{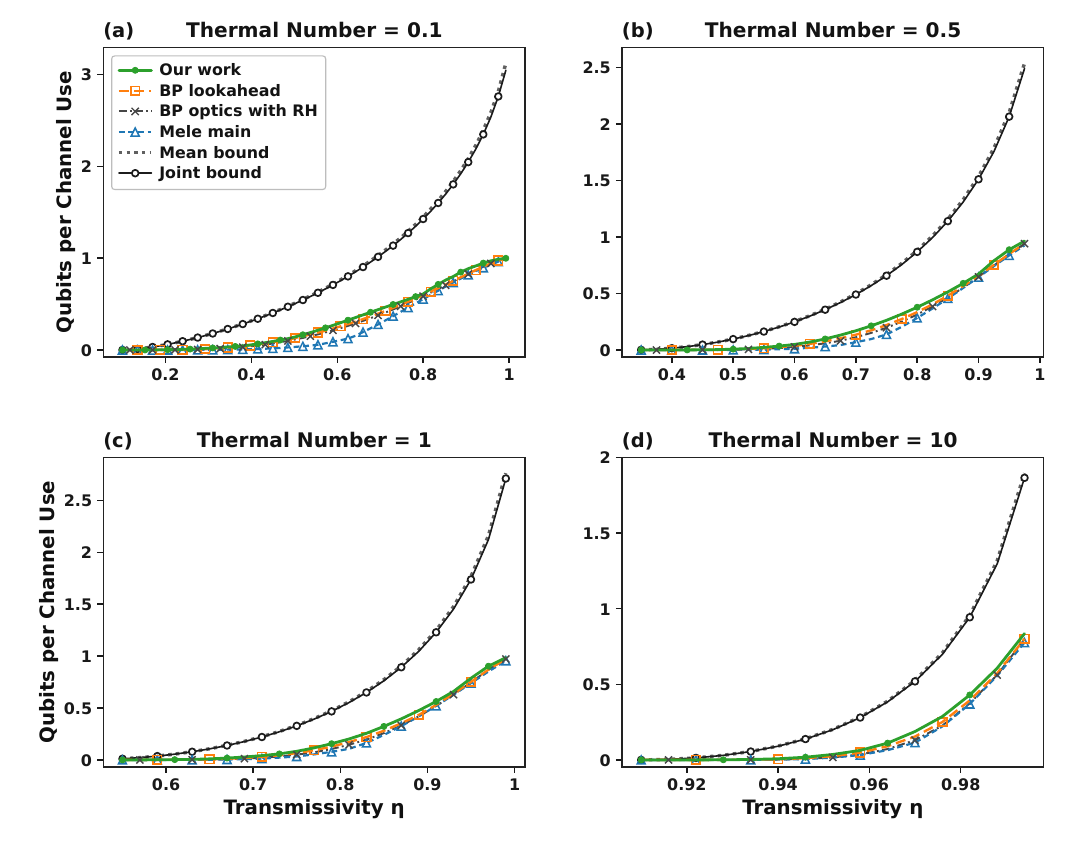}
\caption{Thermal-loss benchmarks. Our coherent protocol and joint upper bound use $N_s=3.2$ and $P=10$. Reference curves retain their original constraints and include both BP variants~\cite{Barber2026Thermal}, the Mele et al.\ protocol~\cite{Mele2025}, and the mean-only bound~\cite{Pirandola2026Energy}. Ideal teleportation identifies one ebit with one qubit.}
\label{fig:sm1}
\end{figure*}

\begin{figure*}[tbp]
\centering
\includegraphics[width=1\textwidth]{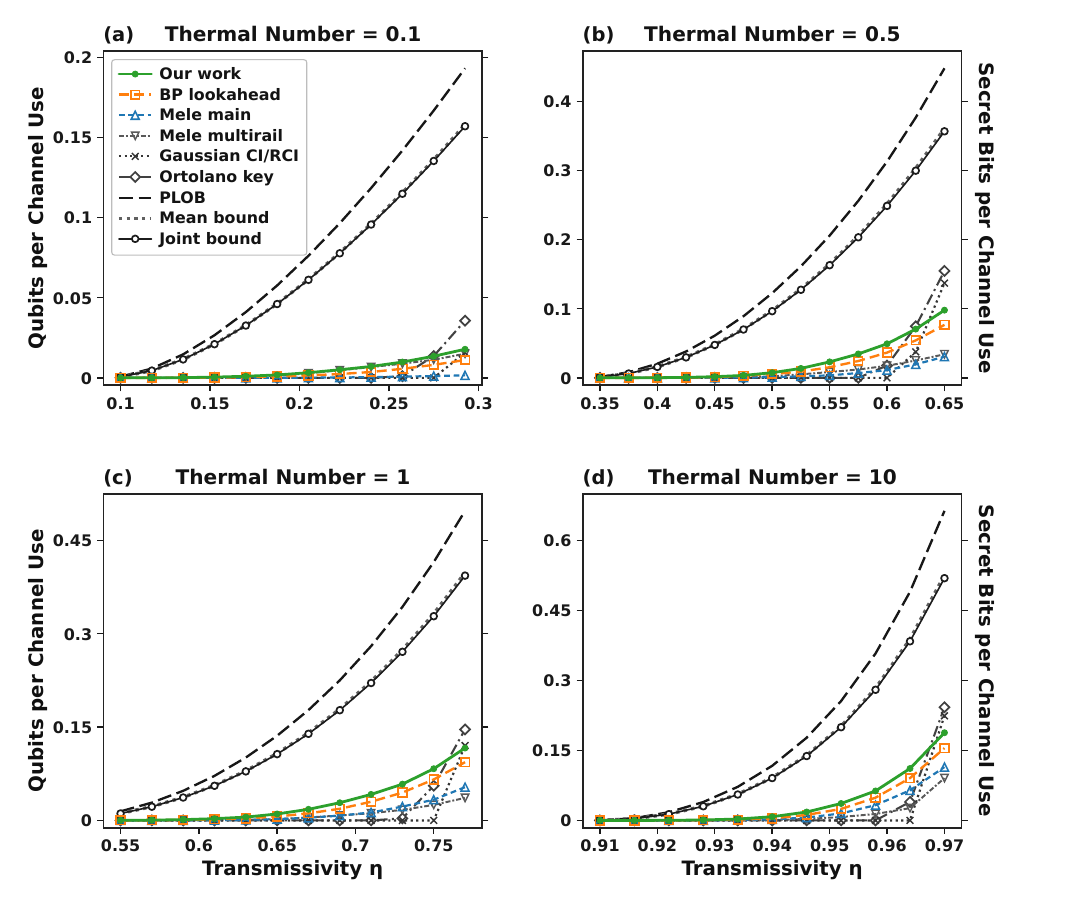}
\caption{Low-noise detail of Fig.~\ref{fig:sm1}. Only the secret-key curve~\cite{Ortolano2026} uses the right axis in secret bits per use. The left axis shows quantum rates and bounds under the respective resource assumptions.}
\label{fig:sm2}
\end{figure*}

\begin{figure*}[tbp]
\centering
\includegraphics[width=0.88\textwidth]{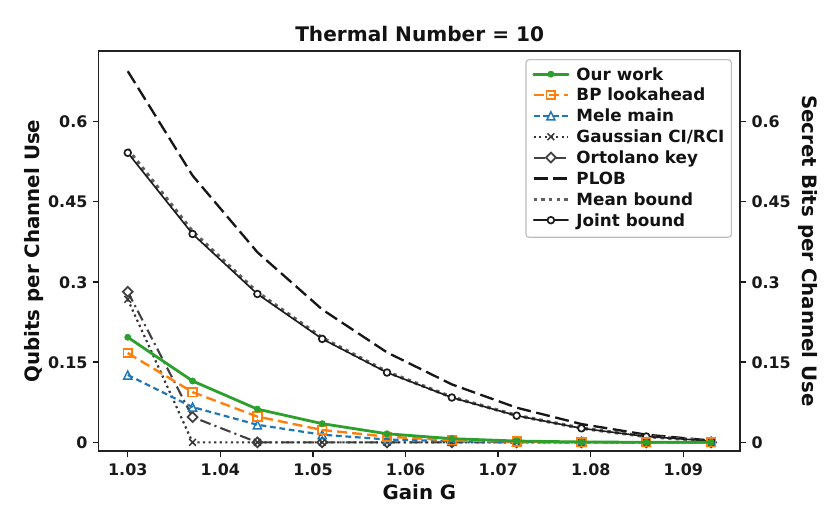}
\caption{Thermal amplification at $\bar n=10$ and $G\in[1.030,1.093]$. Our protocol and joint bound use $N_s=3.2$ and $P=10$. Reference curves retain their original constraints. Only the secret-key rate~\cite{Ortolano2026} uses the right axis.}
\label{fig:sm3}
\end{figure*}

\begin{figure*}[tbp]
\centering
\includegraphics[width=0.88\textwidth]{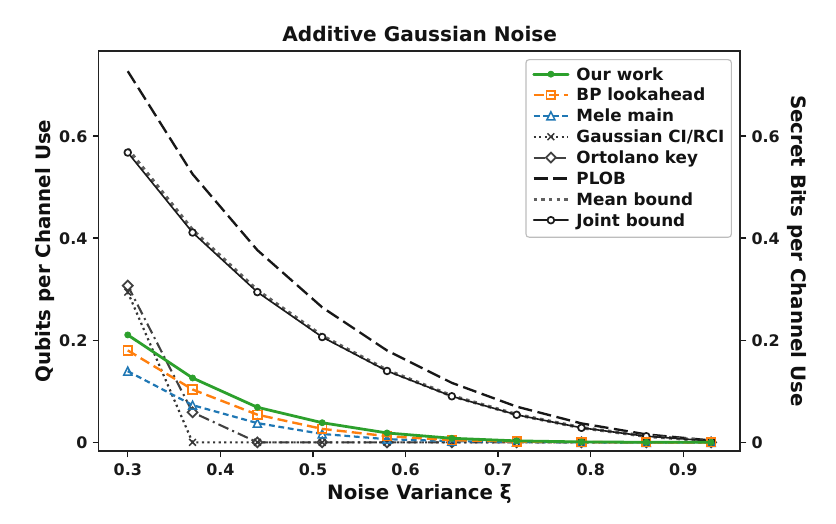}
\caption{Additive Gaussian noise at $\xi\in[0.30,0.93]$. Each curve uses the same constraints as its counterpart in Fig.~\ref{fig:sm3}. Only the secret-key rate~\cite{Ortolano2026} uses the right axis.}
\label{fig:sm4}
\end{figure*}

This section presents asymptotic benchmarks across all three phase-insensitive Gaussian channel families.
Figures~\ref{fig:sm1}--\ref{fig:sm4} show our rate $R_3$ and joint bound for $N_s=3.2$ and $P=10$.
We use the benchmark curves from Figs.~1--4 of Ref.~\cite{Barber2026Thermal} (v2), retaining the original assumptions of each method~\cite{GarciaPatron2009RCI,Pirandola2009,Pirandola2017,Mele2025,Ortolano2026}. We also show the mean-only bound~\cite{Pirandola2026Energy}.
Ideal teleportation equates one ebit with one qubit on the left axis. The right axis gives only the secret-key rate~\cite{Ortolano2026}.
Figure~3(b) of the Letter uses the $\bar n=1$ slice of Fig.~\ref{fig:sm1}. Figure~\ref{fig:sm2} magnifies the low-noise regime.

During parameter search, candidate optical configurations are ranked using up to ten rounds of sorted DEJMPS recurrence followed by two-copy VV hashing.
This ranking serves only as a search heuristic.
Only our coherent-protocol curves use the full three-route yield in Eq.~(3) of the Letter.
The BP lookahead benchmark uses optical settings selected by the Mele rate and then takes the larger of the Mele and lookahead yields per outcome [Algorithm~2 of Ref.~\cite{Barber2026Thermal}].
Across $136$ channels, $R_3$ exceeds BP by more than $10^{-6}\text{ ebit/use}$ on $97.8\%$ of the samples and agrees within this tolerance elsewhere.
The ratio of the two sample means is $1.080$.

\section*{S3. Optical Advantage Bounds, Ablations, and Imperfections}

This section supports Fig.~3(a), the matched-budget comparisons, the ablation checks, and the device-imperfection tests in the main Letter.
At each of $8{,}326$ sampled settings we compare one selected coherent device with the entire single-window two-Fock family under identical distillation.
Both sides use up to ten rounds of sorted DEJMPS recurrence followed by two-copy VV hashing, optimizing stopping depth and Bell partition per flag.
Coherent lower bounds $L$ are verified using rigorous interval arithmetic with strict mean photon-number checks and downward-rounded rates.
Each lower bound includes only the realized flags of that configuration.

\begin{figure*}[tbp]
\centering
\includegraphics[width=1\textwidth]{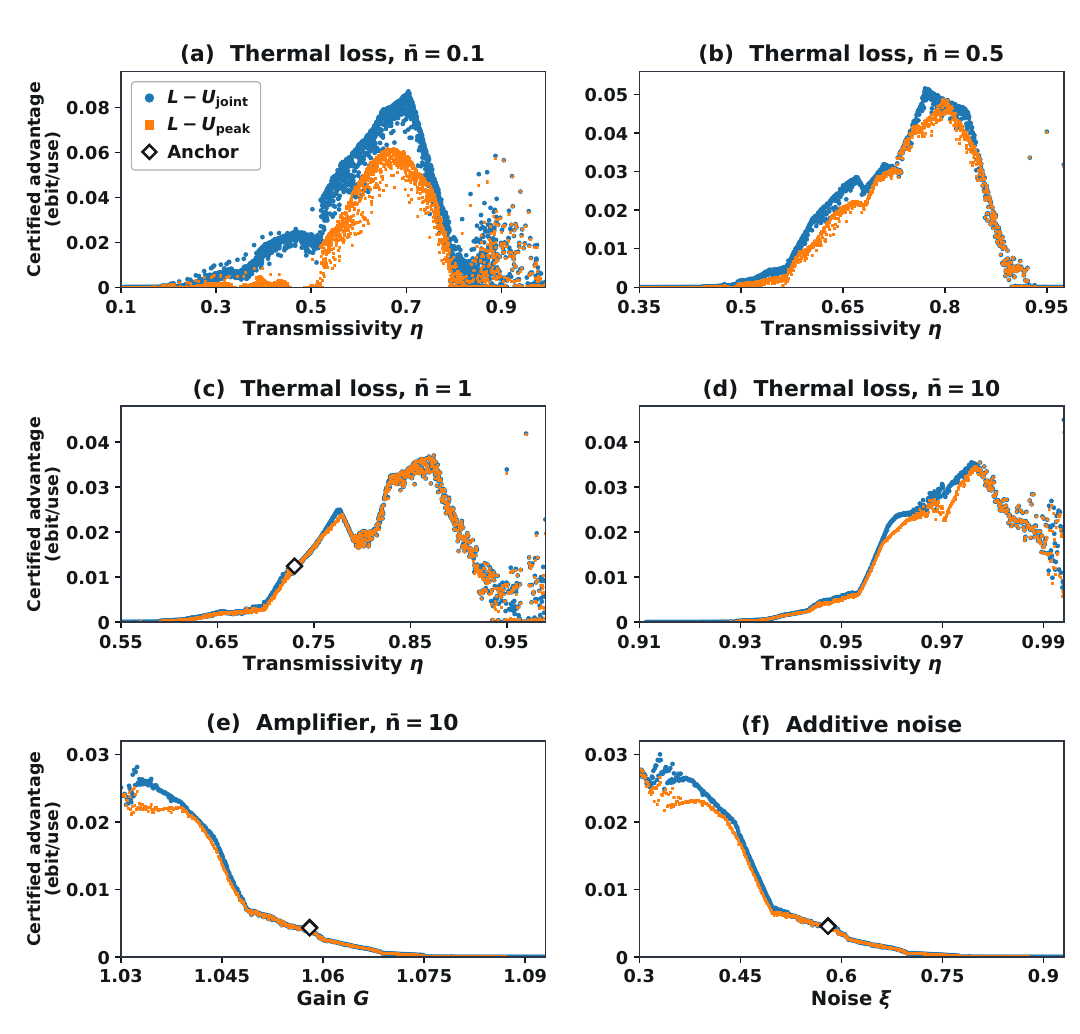}
\caption{Positive rate margins $L-U>0$ under up to ten sorted DEJMPS rounds and two-copy VV hashing. The two-Fock family obeys either both photon limits or the peak limit alone. Diamonds mark the three representative channels.}
\label{fig:sm5}
\end{figure*}

For the single-window two-Fock family on input pair $\{n,n+d\}$, the lower-level weight $t$ lies in $[0,1]$ under $P=10$.
Imposing $N_s=3.2$ restricts $t\ge\max\{0,(n+d-3.2)/d\}$.
Each output window accepts at most $d$ consecutive starting indices sharing one common input bias interval.
For $v>0$, coupling the output photon number to a shifted negative binomial distribution bounds the tail probability above cutoff $K$ by $2^{11}[2v/(2v+1)]^{K-10}$.
We choose $K$ so that this tail is negligible and include it conservatively once per window.
For Bell-diagonal states with largest weight $F$ and $s=(2F-1)_+$, $E_R=1-h_2((1+s)/2)$~\cite{Vedral1997Bell,Vedral1998}. The inequality $E_R\le s^2$ bounds omitted branches.
Rigorous interval arithmetic with piecewise linear lower entropy bounds encloses sorted DEJMPS recurrence and VV hashing.
Subcells are refined until $L>U_{\mathrm{2F}}$ holds or the subdivision limit is reached.
Table~\ref{tab:sm2} lists the resulting bounds at three representative channels, and Fig.~\ref{fig:sm5} maps positive margins $L-U_{\mathrm{2F}}>0$.

\begin{figure*}[tbp]
\centering
\includegraphics[width=1\textwidth]{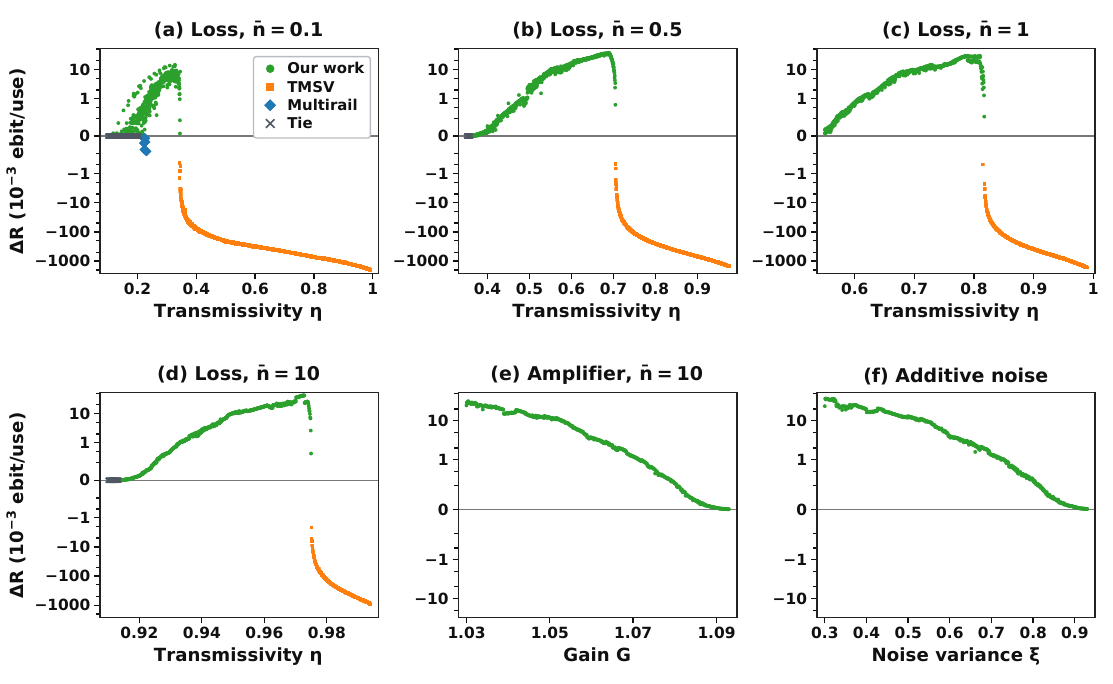}
\caption{Coherent protocol rate $R_3$ minus the largest rate among matched-budget two-Fock, truncated squeezed vacuum, and multirail controls. The vertical axis uses an inverse hyperbolic sine scale in $10^{-3}\text{ ebit/use}$.}
\label{fig:sm6}
\end{figure*}

Figure~\ref{fig:sm6} uses three controls evaluated at $N_s=3.2$ and $P=10$ (two-Fock optics, truncated two-mode squeezed vacuum and multirail encoding).
Our protocol exceeds their pointwise maximum by more than $10^{-6}\text{ ebit/use}$ on $52.9\%$ of the $136$ benchmarks.
It trails mainly at high transmissivity and low noise, partly due to the $1\text{ ebit/use}$ ceiling of single-qubit encodings.
With the selected optical settings fixed, removing AP or restricting each channel to a single distillation protocol reduces the mean rate by less than $0.4\%$.
At each of the three anchors, the joint source and receiver search outperformed the unrotated two-band control for all five paired seeds at each of four search budgets, with AP depth capped at six.

To assess hardware tolerances, we introduce six single-parameter error models one at a time while keeping the optical settings fixed and reselecting the distillation protocol per flag.
These models cover phase diffusion, independent source-angle jitter, common receiver-angle bias, extra pre-receiver loss, projection-label flips, and false heralds, where false heralds replace Bob's qubit with a maximally mixed state.
With AP depth capped at six, $0.1\text{ rad}$ of phase diffusion retains $81.4\%$ of the ideal rate at $(\eta,\nbar)=(0.73,1)$. A false-herald probability of $0.1$ retains $45.5\%$.
These figures represent single-parameter model predictions rather than measured detector specifications.

\begin{table*}[tbp]
\caption{Optical rate bounds (ebit/use) at the three representative channels under sorted DEJMPS recurrence and two-copy VV hashing. The coherent lower bound $L$ is rounded downward, while the two-Fock upper bounds $U_{\mathrm{2F,joint}}$ and $U_{\mathrm{2F,peak}}$ are rounded upward.}
\label{tab:sm2}
\begin{ruledtabular}
\begin{tabular}{lccc}
 & \multicolumn{3}{c}{Rate bounds (ebit/use)} \\
\cline{2-4}
Channel & $L$ & $U_{\mathrm{2F,joint}}$ & $U_{\mathrm{2F,peak}}$ \\
\colrule
Thermal loss ($\eta=0.73$, $\bar n=1$) & $0.0486$ & $0.0362$ & $0.0362$ \\
Thermal amplifier ($G=1.058$, $\bar n=10$) & $0.0120$ & $0.0077$ & $0.0078$ \\
Additive noise ($\xi=0.58$) & $0.0136$ & $0.0090$ & $0.0091$ \\
\end{tabular}
\end{ruledtabular}
\end{table*}

\section*{S4. Joint Capacity Upper Bound and Peak-Cutoff Penalty}

This section proves Proposition~1 and Corollary~1, and explains the numerical upper bounds $U_{10}^{\mathrm{plot}}$ in Table~I and Figs.~\ref{fig:sm1}--\ref{fig:sm4}.
Consider an $n$-use adaptive two-way protocol over $\Phi=\mc{G}_{\tau,v}$, where $\tau>v\ge\max(0,\tau-1)$ and $(\tau,v)\ne(1,0)$.
Every channel input is supported on $\{0,\dots,P\}$.
Let $\mc{P}$ be the distributions on $\{0,\ldots,P\}$ of mean at most $N_s$. The unconditional input laws $p_j$ have average $\bar{p}=n^{-1}\sum_jp_j\in\mc{P}$ of mean $\bar{x}\le N_s$.
We run $s$ independent copies in parallel, synchronized by round $j$.
In forward chronological order, Alice tests whether $|\hat{p}_i-p_{j,i}|\le s^{-1/4}$ for every $i$ before sending round $j$, aborting to a separable state on failure.
Inserting these binary tests from the final round backward in a hybrid comparison shows that each newly inserted test acts on an undisturbed product law $p_j^{\otimes s}$.
Hoeffding's inequality bounds each round's failure probability by $\delta_s=2(P+1)\exp(-2\sqrt{s})$.
Gentle measurement then bounds the total trace-norm disturbance by $n(2\sqrt{\delta_s}+\delta_s)=o(1)$.

For a local pinching $\mc{D}$ into $d$ blocks, $E_R(\mc{D}\rho)\le E_R(\rho)\le E_R(\mc{D}\rho)+\log d$.
Averaging the common output phase over $2\pi l/(sP+1)$ pinches the total input photon number $M\in[0,sP]$ by phase covariance.
Let $q_M$ and $\rho_M$ denote the probability and normalized state of each populated sector. Convexity at the output and strong monotonicity at the input give
\begin{equation}\label{eq:sm_pinch}
\begin{aligned}
&E_R(\Phi_s(\rho))-E_R(\rho)\\
&\le\log(sP+1)+\sum_M q_M[E_R(\Phi_s(\rho_M))-E_R(\rho_M)],
\end{aligned}
\end{equation}
where $\Phi_s=\Phi^{\otimes s}$ acts alongside arbitrary prior quantum memories.

Fix $r>0$ and the entanglement-breaking channel $\Psi=\mc{G}_{r,r}$.
Define $C_-=\sum_{\nu=1}^s c_\nu b_\nu$, $C_+=C_-^\dagger$, $d_u=\binom{s+u-1}{u}$, and $a=\tau/(1+v)$~\cite{Pirandola2026Energy}.
In the $M$-photon sector, the normalized Choi states $J_M,K_M$ of $\Phi_s,\Psi_s$ split into $k$-output blocks [Appendix~C of Ref.~\cite{Pirandola2026Energy}]. For $K_M$ substitute $\tau=v=r$ in
\begin{equation}\label{eq:sm_choi}
\begin{aligned}J_{M,k}&=\frac{1}{d_M(1+v)^{s+k}}\sum_{j=0}^{\min(M,k)}(1-a)^{M-j}a^j v^{k-j}\\ &\quad\times\frac{C_+^j C_-^j}{(j!)^2}.\end{aligned}
\end{equation}
From $[C_-,C_+]=s+N_R+N_B$, the operator $C_+C_-$ has strictly increasing eigenvalues $h(A-h)$ with $A=s+M+k-1$.
Its orthogonal projectors $\Pi_{kh}$ have rank $d_{kh}=d_{M-h}d_{k-h}-d_{M-h-1}d_{k-h-1}$ with $d_{-1}=0$.
Passive mode-rotation invariance forces every normalized $\Pi_{kh}/d_{kh}$ to have reference marginal $I_M/d_M$.
Thus $\Phi_s$ and $\Psi_s$ arise from one controlled channel with mixing weights $\pi_{kh}=\operatorname{Tr}(\Pi_{kh}J_M)$ and $\kappa_{kh}=d_{kh}\mu_{kh}$, where $\mu_{kh}=r^k\binom{A}{h}/[d_M(1+r)^{s+M+k}]>0$.
Data processing gives $D(\Phi_s(\rho_M)\|\Psi_s(\sigma_M))\le D(\rho_M\|\sigma_M)+D(J_M\|K_M)$ for arbitrary memories and comparison states.
Let $M/s\to x$, $y=\tau x+v$, $L=1+x+y$ and $u=y/(1+x)$.
Normal ordering gives $\mathbb{E}k=\tau M+sv$, $\mathrm{Var}(k)=O(s+M)$, $\mathbb{E}(C_+C_-)=\tau M(s+M-1)+vM$ and $\mathrm{Var}(C_+C_-)=O(s^3)$.
Thus $k/s\to y$ and $h/s\to t$ in probability, where $t$ is the smaller root of $t(L-t)=\tau x(1+x)$.
Write $D_{s,M}=D(J_M\|K_M)=-H(\pi)-\mathbb{E}_{\pi}\log_2(d_{kh}\mu_{kh})$.
Here $H(\pi)\le g(\tau M+sv)+\log_2(M+1)=o(s)$, with $g$ defined below.
On the support, $-s^{-1}\log_2(d_{kh}\mu_{kh})=O(1+k/s)$, uniformly integrable by the second-moment bound.
Stirling's formula gives $s^{-1}\log_2 d_{kh}\to g(x-t)+g(y-t)$ and $s^{-1}\log_2\binom{A}{h}\to Lh_2(t/L)$ in probability.
Substituting in $D_{s,M}$ and using $F$ from Eq.~(12) of Ref.~\cite{Pirandola2026Energy} by continuity at the endpoints yields
\[
\begin{aligned}
G_r(x)&=\lim_{s\to\infty}D_{s,M}/s\\
&=F(x)+L\log_2\frac{1+r}{1+u}+y\log_2\frac{u}{r}.
\end{aligned}
\]
For $y>0$ the derivative in $r$ has the sign of $(1+x)r-y$, giving the minimum $F(x)$ at $r=u$. For $x=v=0$ the last term is zero and the infimum is approached as $r\downarrow0$.

For fixed $r$, use a product of the two sector purifications as a single input in sector $M_1+M_2$. The controlled-channel inequality with identical inputs and additivity on the two product outputs give
\[
D_{s_1+s_2,M_1+M_2}\ge D_{s_1,M_1}+D_{s_2,M_2}.
\]
Taking $M_i/s_i\to x_i$ and $s_1/(s_1+s_2)\to\lambda$ proves concavity of $G_r$. Nonnegativity on $[0,\infty)$ then implies monotonicity.

Choose a separable state $\sigma$ within $1/s$ of $E_R(\rho_M)$.
Let $\Pi$ project Alice's share onto the intersection of the accepted frequency window and the total-photon sector $M$, and set $c=\operatorname{Tr}(\Pi\sigma)$.
This gives $D(\rho_M\|\Pi\sigma\Pi/c)-\log c\le D(\rho_M\|\sigma)$.
Bob then pinches a $d$-bin output histogram $Z$, adding back at most $d\log(s+1)$.
Reweighting the separable output blocks to the real histogram $P_Z$ subtracts $D(P_Z\|Q_Z)$.
For positive weights $w_z$, define $d_i(w)=\sum_z A_{zi}\log w_z-\log\sum_z B_{zi}w_z$, where $A_{zi}$ and $B_{zi}$ are the column-stochastic output-bin probabilities on input $\ket{i}$.
Even with cross-copy correlations inside the frequency window, $D(P_Z\|Q_Z)\ge s\sum_i p_{j,i}d_i(w)-o(s)$.
Fix $r=(\tau N_s+v)/(1+N_s)$ so that $v<r<\tau$ and $G_r(N_s)=F(N_s)$.
For $b>0$, choose $0\le\lambda\le [F(N_s+b)-F(N_s)]/b$.
Since $G_r(N_s+b)\ge F(N_s+b)$, concavity bounds the left secant slope of $G_r$ at $N_s$ from below by $\lambda$.
Let $L_s$ count successful projections onto the $m$-pair target among the $s$ copies.
On any separable state, $\mathbb{E}_{\mathrm{sep}}z^{L_s}\le[1+(z-1)2^{-m}]^s$ for $z\ge 1$.
Averaging across rounds by concavity of $G_r$ and applying $G_r(\bar{x})\le F(N_s)-\lambda(N_s-\bar{x})$ yields
\begin{equation}\label{eq:sm_adaptive}
\frac{(1-\varepsilon)m-h_2(\varepsilon)}{n}\le F(N_s)-\lambda(N_s-\bar{x})-\sum_{i=0}^P\bar{p}_i d_i(w).
\end{equation}
Setting $\lambda=0$, applying Jensen's inequality, optimizing $w$, and taking $\varepsilon\to 0$ gives $Q_2(\Phi;N_s,P)\le U_F=F(N_s)-\min_{p\in\mc{P}}D(Ap\|Bp)$.

To prove $U_F<F(N_s)$, take the finite histogram on counts $0,\dots,2P+1$ plus one tail bin.
With $u=1-z$, the output generating functions are $A_i(z)=[1+(v-\tau)u]^i/(1+vu)^{i+1}$ and $B_i(z)=(1+ru)^{-i-1}$.
Suppose $Ap$ and $Bp$ matched on all $2P+2$ counts and the tail bin.
Clearing denominators by $(1+vu)^{P+1}(1+ru)^{P+1}$ would yield a polynomial of degree at most $2P+1$ with a zero of order at least $2P+2$ at $z=0$, forcing it to vanish identically.
This contradicts the pole of $\sum_i p_i B_i(z)$ at $z=1+1/r$, where $\sum_i p_i A_i(z)$ is regular.
Compactness of $\mc{P}$ and lower semicontinuity of $D$ therefore guarantee $U_F<F(N_s)$.

The cutoff ensures the Gibbs condition and $S(B)\le g(\tau P+v)<\infty$. We may therefore apply the energy-constrained squashed entanglement converse [Theorem~4 of Ref.~\cite{Davis2018Energy}].
Phase covariance gives $Q_2(\Phi;N_s,P)\le\max_{p\in\mc{P}}[H(p)-I(R;E)/2]$ for purification $\sum_i\sqrt{p_i}\ket{i}_R\ket{i}$.
Testing whether both environment modes remain in vacuum gives binary laws $T_i=(z_i,1-z_i)$ with $z_i=(1+v)^{-1}[\tau/(1+v)^2]^i$.
Let $q_i\propto x^i$, with $x=1$ if $N_s\ge P/2$ and otherwise $0<x<1$ chosen to attain mean $N_s$, so $H(q)=H_P(N_s)$.
For any feasible $p$ with mean $\mu_p$, we have $H(q)-H(p)=D(p\|q)+(\mu_p-\mu_q)\log x\ge D(p\|q)$.
Write $\bar T_p=\sum_i p_i T_i$ and $b_i=\langle\sqrt{T_i},\sqrt{\bar T_p}\rangle$.
Data processing and Jensen's inequality give $I(R;E)\ge\sum_i p_iD(T_i\|\bar T_p)\ge-2\sum_i p_i\log b_i$.
Since $RBE$ is pure, every feasible $p$ obeys
\begin{equation}\label{eq:sm_uh}
\begin{aligned}
 H_P(N_s)-\tfrac12 I(R;B)
 &\ge D(p\|q)-\sum_i p_i\log b_i\\
 &\ge-\log\sum_i q_i b_i\\
 &\ge-\tfrac12\log\left\|\sum_i q_i\sqrt{T_i}\right\|_2^2\\
 &\equiv\Delta_H>0 .
\end{aligned}
\end{equation}
Here $\sqrt{T_0}$ and $\sqrt{T_1}$ differ because $\tau/(1+v)^2<1$, and both have positive $q$-weight.
Thus $U_H=H_P(N_s)-\Delta_H$ bounds the entire feasible set, proving $Q_2\le U_P=\min\{U_F,U_H\}<\min\{F(N_s),H_P(N_s)\}$.
The plotted bound $U_{10}^{\mathrm{plot}}$ evaluates Eq.~\eqref{eq:sm_adaptive} directly with $N_s=3.2$ and $25$ bins.
At the lowest-noise thermal-loss point, it is refined by a covariant measure-and-prepare bound on the pure-loss first stage.

\emph{Proof of Corollary~1.}---Write $x=N_s$ and $y=\tau x+v$, and let $z$ be the smaller root of $z(1+x+y-z)=\tau x(1+x)$.
Define $g(b)=(b+1)\log_2(b+1)-b\log_2 b$ with $g(0)=0$.
Sending one mode of a two-mode squeezed vacuum of mean $x$ yields symplectic eigenvalues $1+2(x-z)$ and $1+2(y-z)$.
Apply the hashing inequality~\cite{DevetakWinter2005Hashing} in either direction and take the energy-cutoff limit [Appendix~E.3 of Ref.~\cite{Pirandola2026Energy}]. Allowing zero delivery gives
\begin{equation}\label{eq:sm_tmsv_rate}
R(v)=[\max\{g(x),g(y)\}-g(x-z)-g(y-z)]_+.
\end{equation}
At $v_0=\max\{0,\tau-1\}$, reverse hashing ($B\to A$)~\cite{Pirandola2009,GarciaPatron2009RCI} gives $g(x)-g((1-\tau)x)$ for pure loss.
For quantum-limited amplification, forward hashing ($A\to B$) gives $g(y)-g(y-x)$.
Both rates attain the respective mean-only two-way capacities~\cite{PirandolaEndpoints2026}.
For $\tau\ne1$, these rates equal $F(x)$, so Proposition~1 gives an endpoint upper bound $U_0<R(v_0)$ for the jointly constrained capacity.
At $\tau=1$, $U_0=H_P(x)<g(x)$ suffices because the unconstrained thermal maximizer has a nonzero tail.
By continuity, choose $\delta>0$ such that $R(v_0+\delta)>U_0$.
Because increasing $v$ at fixed $\tau$ amounts to adding independent Gaussian noise locally at the receiver, both capacities are nonincreasing in $v$.
For every $v\in[v_0,v_0+\delta]$, we therefore obtain
\begin{equation}\label{eq:sm_peak_chain}
Q_2(\mc{G}_{\tau,v};x,P)\le U_0 < R(v_0+\delta)\le Q_2(\mc{G}_{\tau,v};x).
\end{equation}
Table~\ref{tab:peak_cost} lists verified sufficient intervals at $N_s=3.2$ and $P=10$ across the three channel families.

\begin{table*}[tbp]
\caption{Sufficient excess-noise intervals $0\le v-v_0\le\delta$ for a strict peak-cutoff capacity penalty at $N_s=3.2$ and $P=10$. Upper bounds $U_0$ are rounded upward and lower bounds $R(v_0+\delta)$ and the gap are rounded downward, in ebit/use. Endpoints need not be maximal.}
\label{tab:peak_cost}
\begin{ruledtabular}
\begin{tabular}{lcccc}
Channel & $\delta$ & $U_0$ & $R(v_0+\delta)$ & Gap \\
\colrule
Thermal loss ($\eta=0.73$) & $4.27\times 10^{-4}$ & $1.4563$ & $1.4573$ & $1.12\times 10^{-3}$ \\
Thermal amplifier ($G=1.058$) & $4.96\times 10^{-4}$ & $2.5111$ & $2.5128$ & $1.78\times 10^{-3}$ \\
Additive noise ($\tau=1$) & $1.52\times 10^{-3}$ & $3.2175$ & $3.2265$ & $9.08\times 10^{-3}$ \\
\end{tabular}
\end{ruledtabular}
\end{table*}

\section*{S5. Irreversible Cost of Bell Diagonalization}

This section proves Theorem~1, derives the single-copy simulation reserve bound, presents the direct quantitative test on benchmark optical configurations, and summarizes the two-Fock extensions.

\emph{Local Bell basis equivalence and discarded coherences.}---For each public flag, write the normalized real X state $\rho_f=\omega_f/p_f$ with computational-basis diagonal $(a,b,c,e)$ and real antidiagonal entries $w=\rho_{00,11}$ and $z=\rho_{01,10}$.
In the ordered Bell basis $(\Phi^+,\Phi^-,\Psi^+,\Psi^-)$, the only off-diagonal entries above the diagonal are $(a-e)/2$ and $(b-c)/2$, while $w$ and $z$ enter the Bell-population differences.
The difference $\rho_f-\mc{T}(\rho_f)$ lies in the real span of $Z\otimes I$ and $I\otimes Z$, which has zero expectation on every maximally entangled state.
Any other local Bell basis therefore acts by a doubly stochastic matrix of squared overlaps.
By Birkhoff's theorem, local Pauli and Clifford permutations~\cite{Dehaene2003BellPermutations} simulate any other local Bell basis from the standard twirl $\mc{T}$, so bounding $\mc{T}$ suffices.

For an entangled flag, local Bell permutations place the negative partial-transpose block at $01,10$, arrange $b\ge c$, and make $w,z\ge 0$, so $ae\ge w^2>bc\ge z^2$.
Set $u=(b+c)/2$, $\chi=(b-c)/2$, and $\rho_{f,t}=\mc{T}(\rho_f)+t[\rho_f-\mc{T}(\rho_f)]$ for $0\le t\le 1$.
The odd populations are $b_t=u+t\chi$ and $c_t=u-t\chi$.
Their geometric mean governs raw entanglement, whereas their arithmetic mean governs entanglement after twirling, even though all $t$ share the same four Bell probabilities.

\emph{Exact single-copy simulation with reserved pairs.}---Write $T=\mc{T}(\rho_f)$.
Before processing each pair, Alice and Bob draw an independent random bit.
With probability $r$, they reserve the raw pair for later distillation and prepare a separable state in a second register.
With probability $1-r$, they apply a trace-preserving LOCC map to the pair and place its output in the second register.
Discarding the random bit and internal flags, we require the reduced state of the second register to equal $T$.
For an entangled $\rho_{f,t}$, the maximum reserve probability is
\begin{equation}\label{eq:coh_r}
r_\star(t)=
\begin{cases}
 1,& w\le u,\\[1pt]
 \dfrac{(u+t\chi-w)^2}{w^2-u^2+t^2\chi^2}, & u<w<u+t\chi,\\[4pt]
 0,& w>u,\ w\ge u+t\chi .
\end{cases}
\end{equation}
To prove the converse on $r$, write $B=b_t$ and $C=c_t$.
For $w>u$, the largest Bell weight of $T$ is $1/2+w-u$.
For any trace-preserving LOCC map $\Lambda$, set $E=\Lambda^\dagger(\Phi^+)$ and let $\Gamma$ denote partial transposition on Bob.
Since $\Gamma\Lambda\Gamma$ is a channel and $(\Phi^+)^\Gamma\le I/2$, the operator $X=I/2-E^\Gamma$ satisfies $X\ge 0$ and $X_{ii}\le 1/2$, specializing the two-qubit singlet-fraction bound of Ref.~\cite{VV2003Teleportation} to an X state.
Bounding the off-diagonal entry of $X$ by the geometric mean of its diagonal entries gives
\begin{equation}\label{eq:sm_singlet}
2\operatorname{Tr}(E\rho_{f,t})-1 \le \max_{0\le l,h\le 1}(2wlh-Bl^2-Ch^2),
\end{equation}
which equals $w^2/B-C$ for $B>w$ and $2w-B-C$ for $B\le w$.
The reserved branch contributes at most $1/2$ to the Bell overlap.
Multiplying the right side by $1-r$ must therefore reach at least $2w-B-C$, proving the upper bound on $r$.

For attainment, $T$ is separable when $w\le u$, and immediate twirling suffices when $B\le w$.
For $u<w<B$, set $h=w/B$ and $\alpha=(2w-B-C)/(w^2/B-C)=1-r_\star(t)$.
With probability $\alpha$, Alice and Bob use local filtering~\cite{Verstraete2001Filtering}. They apply $\operatorname{diag}(\sqrt{h},1)$ and $\operatorname{diag}(1,\sqrt{h})$, respectively, and twirl on joint success.
This produces the unnormalized Bell vector $V=(hT_1,hT_2,(h^2B+C+2hz)/2,(h^2B+C-2hz)/2)$.
On failure or when the filter is not applied, they locally prepare the separable Bell-diagonal state $S=(T-\alpha V)/(1-\alpha\sum_j V_j)$, whose leading weight is $1/2$ and whose entries are nonnegative.
Discarding the internal flags reproduces $T$ exactly while reserving a fraction $r_\star(t)$ of raw pairs.

Let $\Omega_t$ denote the complete flagged ensemble including erasures, and let $\ell_f(t)$ be any achievable conditional yield per retained pair, including local success costs.
For $0\le s<t\le 1$, Alice and Bob forward each input with probability $s/t$ and simulate $T$ otherwise.
This delivers $\Omega_s^{\otimes n}$ exactly to arm~I's joint decoder while reserving quotas just below $np_f(1-s/t)r_{\star,f}(t)$ for independent distillation.
Applying a union bound to commuting target projectors and taking the asymptotic limit yields
\begin{equation}\label{eq:coh_gap}
D(\Omega_t)-D(\Omega_s)\ge (1-s/t)\sum_{f\ \text{entangled at }t} p_f r_{\star,f}(t)\ell_f(t),
\end{equation}
without assuming additivity of $D$.
For $u>0$, put $X=t\chi/u$ and $Y=w/u$. Then $X^2+Y^2>1$ ensures entanglement and hence distillability~\cite{Horodecki1997Distill}.
If also $Y<1+X$, Eq.~\eqref{eq:coh_r} leaves a positive fraction in reserve. Thus Eq.~\eqref{eq:coh_gap} gives strict loss for $0\le s<t$ [Fig.~1(b)].
In Fig.~1(c), the three curves correspond to flag $(0,1,0)$ at thermal loss $(\eta,\nbar)=(0.8525,0.1)$, flag $(0,2,0)$ at thermal amplifier $(G,\nbar)=(1.03,10)$, and flag $(0,0,1)$ at additive noise $\xi=0.30$.

\emph{Proof of Theorem~1.}---Take $n_0=0$, $d=2$, zero receiver shift, $A=\delta=1/100$, and $\lambda=1/8$.
Prepare the normalized state
\begin{equation}\label{eq:sm_four_state}
\begin{aligned}
\sqrt{Z}\ket{\psi}&=\ket{0}_A(\ket{0}+\sqrt{24}A\ket{4})_B\\
&\quad+\lambda\ket{1}_A(\sqrt{2}\ket{2}+\sqrt{720}A\ket{6})_B,
\end{aligned}
\end{equation}
where $Z\approx 1.035$ fixes normalization, giving mean photon number $0.076$ and peak photon number $6$.
In each band, set the two receiver angles at residue $0$ to $\arctan(\sqrt{24}\delta)$ and $\arctan(\sqrt{360}\delta)$, and set both angles at residue $1$ to zero.
Retain all eight flags plus erasure, with highest projected level $\ket{15}$.
For $0<v<\tau$, set $g=1+v$, $p=1-\tau/g$, $u=v/g$, and $k=\sqrt{\tau}/g$, so $k^2-pu=(\tau-v)/g>0$.
Define the bilinear form $\mc{M}(X^xY^y,X^zY^r)=g\sqrt{x!y!z!r!}\,\bra{r}\mc{G}_{\tau,v}(\ket{x}\bra{z})\ket{y}$, which vanishes unless $x+y=z+r$.
For $j\in\{0,13\}$, set $P_0=(1+AX^4)(1+\delta Y^4)$ and $P_{13}=(1+AX^4)Y^{13}$, and let $(B_j,H_j,C_j)$ be the entries of $\mc{M}$ on $(Y^2P_j,X^2P_j)$.
The flags $(0,0,0)$ and $(1,1,1)$ then have unnormalized entries $(b_j,c_j,w_j)=(q_j^2/gZ)(\gamma_j^2 B_j,\lambda^2 C_j,\lambda\gamma_j H_j)$.
Here $q_0=(1+24\delta^2)^{-1/2}$, $q_{13}=1/\sqrt{13!}$, $\gamma_0=q_0^{-1}/\sqrt{2+720\delta^2}$, and $\gamma_{13}=1/\sqrt{210}$.
For $0<A,\delta\le 1/20$ and $\lambda>0$, exact polynomial division of $H_j^2-B_jC_j$ by $k^2-pu$ leaves zero remainder and strictly positive quotients.
This proves $w_j^2>b_jc_j$ on both flags whenever $v>0$.
The same expansion yields $k^2B_0\ge u^2H_0$, $k^2C_0\ge p^2H_0$, and $35u^2C_{13}\ge 12k^2H_{13}$, giving
\begin{equation}\label{eq:sm_ratio_prod}
\frac{b_0}{w_0}\frac{c_{13}}{w_{13}}\ge \gamma_0\sqrt{210}\,\frac{12}{35}>1.
\end{equation}
At least one of these two entangled flags therefore admits a positive reserve, proving $D_{\mathrm{R}}>D_{\mathrm{I}}$ by Eq.~\eqref{eq:coh_gap}.

At pure loss $v=0$, only the lower band occurs and flag $(0,0,0)$ obeys $w_0^2>b_0c_0$.
For $0<\tau\le 3/25$, $c_0/w_0\ge(\lambda/\gamma_0)(1-\tau)^2/\tau>1$ gives a positive reserve directly.
For $3/25\le\tau\le 1$, reverse coherent information on flag $(0,0,0)$~\cite{DevetakWinter2005Hashing} minus the flagged Bell relative entropy upper bound $\sum_f U_f$~\cite{Vedral1997Bell,Vedral1998} exceeds $10^{-4}\text{ ebit/use}$ across a finite rational partition of $[3/25,1]$ verified by interval arithmetic.
For $v\ge\tau$, the channel is entanglement breaking and both yields vanish.

\begin{figure*}[tbp]
\centering
\includegraphics[width=0.98\textwidth]{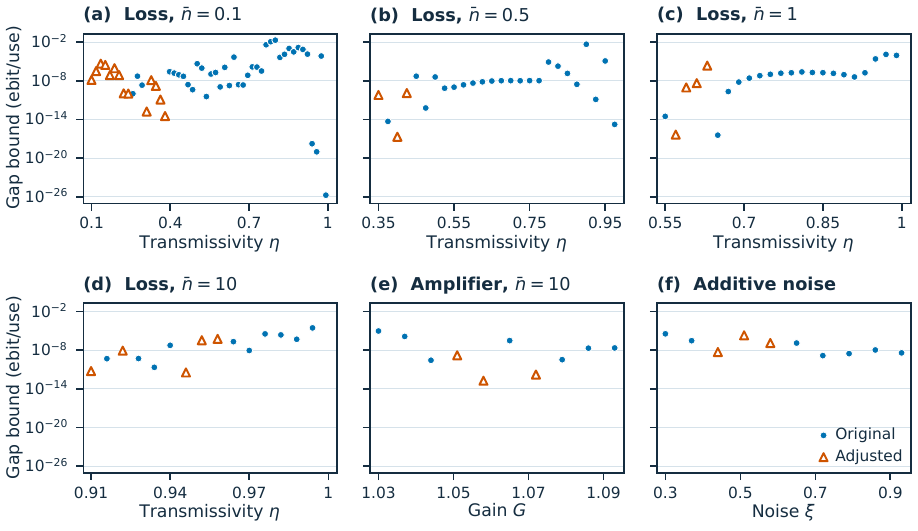}
\caption{Verified lower bounds on $D_{\mathrm{R}}-D_{\mathrm{I}}$ per channel use. Circles mark the $104$ benchmark optical configurations with a strict gap, taking the larger of the reserve bound and the direct hashing minus Bell relative entropy bound. Triangles show separate existence witnesses at the remaining $32$ channels after shifting one shared receiver angle in both arms while keeping the source fixed.}
\label{fig:coh_devices}
\end{figure*}

\emph{Direct hashing comparison and benchmark configurations.}---A complementary quantitative bound replaces the reserve step with direct reverse hashing on selected raw flags minus the flagged Bell relative entropy bound $U=\sum_{F_f>1/2}p_f[1-h_2(F_f)]$ across all flags.
At thermal loss $(\eta,\nbar)=(0.8,0.1)$ under $N_s=3.2$ and $P=10$, the benchmark optical configuration occupies levels $\{1,4,7,10\}$ with mean photon number $2.80$.
Reverse hashing on flags $(0,0,0)$ and $(0,1,0)$ alone exceeds $0.6377\text{ ebit/use}$, whereas $U<0.617\text{ ebit/use}$ across all twelve flags.
This yields an irreversible loss exceeding $0.020\text{ ebit/use}$.
Figure~\ref{fig:coh_devices} displays the verified lower bounds on $D_{\mathrm{R}}-D_{\mathrm{I}}$ across all $136$ benchmark channels.
The criterion verifies a strict gap directly on $104$ channels.
On each of the remaining $32$ channels, shifting one shared receiver angle by at most $0.2\text{ rad}$ in both arms with the source fixed provides a separate existence witness.

\emph{Two-Fock special cases.}---For completeness, consider the simpler zero-rotation probe $\sqrt{x}\ket{0,m}+\sqrt{1-x}\ket{1,m+d}$ with $0<x<1$, $m\ge 0$, and $d\ge 1$ with disjoint pair projections at $j=m$ and $j=m+2d$.
By Newton's inequalities and log-concavity of the transition probabilities, this probe also obeys $D_{\mathrm{R}}>D_{\mathrm{I}}$ for all $0<v<\tau$.
At $m=0$, $d=2$, and $x=32/33$, flags $j=0$ and $j=8$ satisfy $b/w=u=\sqrt{32}\,v^2/\tau$ and $c/w>4/u$, making at least one flag separable after twirling.
At pure loss $v=0$ with $x\ge 1/2$, reverse hashing on $j=0$ strictly exceeds the Bell relative entropy bound, by more than $\tau^2/33$ for $m=0$, $d=2$, and $x=32/33$.

\section*{S6. Finite-Blocklength Analysis and Protocols}

\begin{figure*}[tbp]
\centering
\includegraphics[width=1\textwidth]{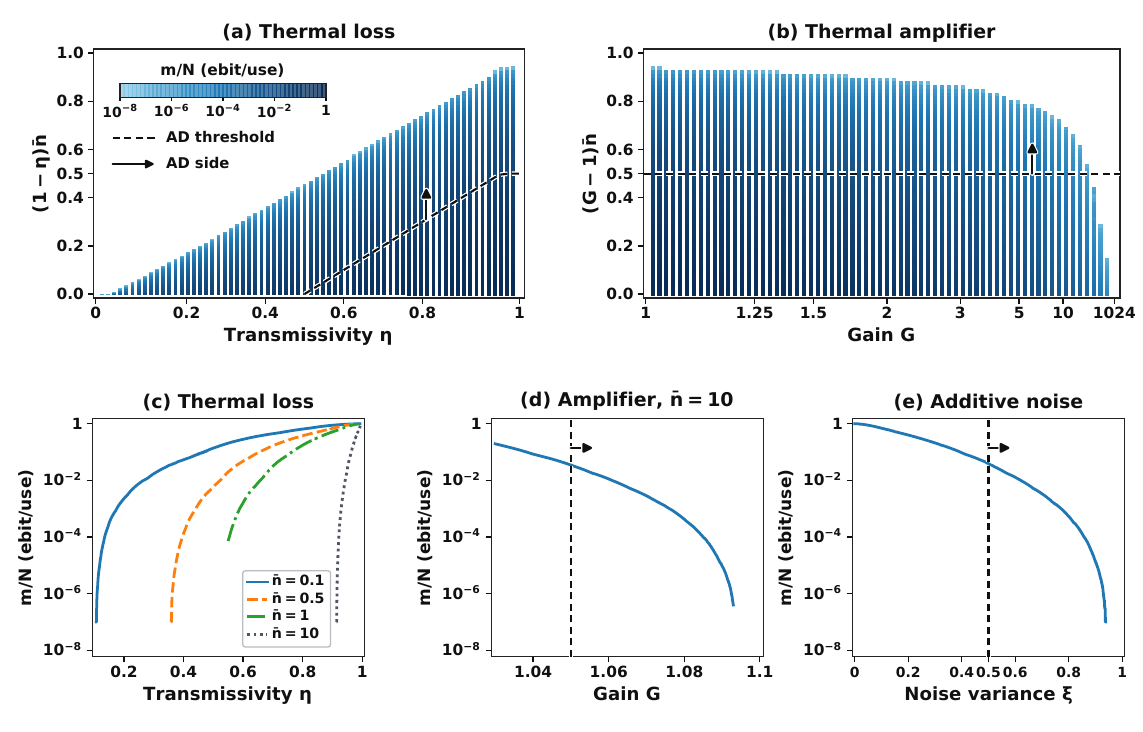}
\caption{Finite-blocklength entanglement delivery at $N=10^7$, $\varepsilon=10^{-3}$, $N_s=3.2$, and $P=10$. Only positive targets are plotted. Blank areas include unsampled points and points without a positive target. Dashed lines and arrows denote the antidegradable threshold and side. In (a) and (b), sampled values of $\eta$ and $G$, respectively, are displayed as equally spaced columns, with horizontal ticks giving physical values on these nonlinear axes.}
\label{fig:sm7}
\end{figure*}

\begin{figure*}[tbp]
\centering
\includegraphics[width=1\textwidth]{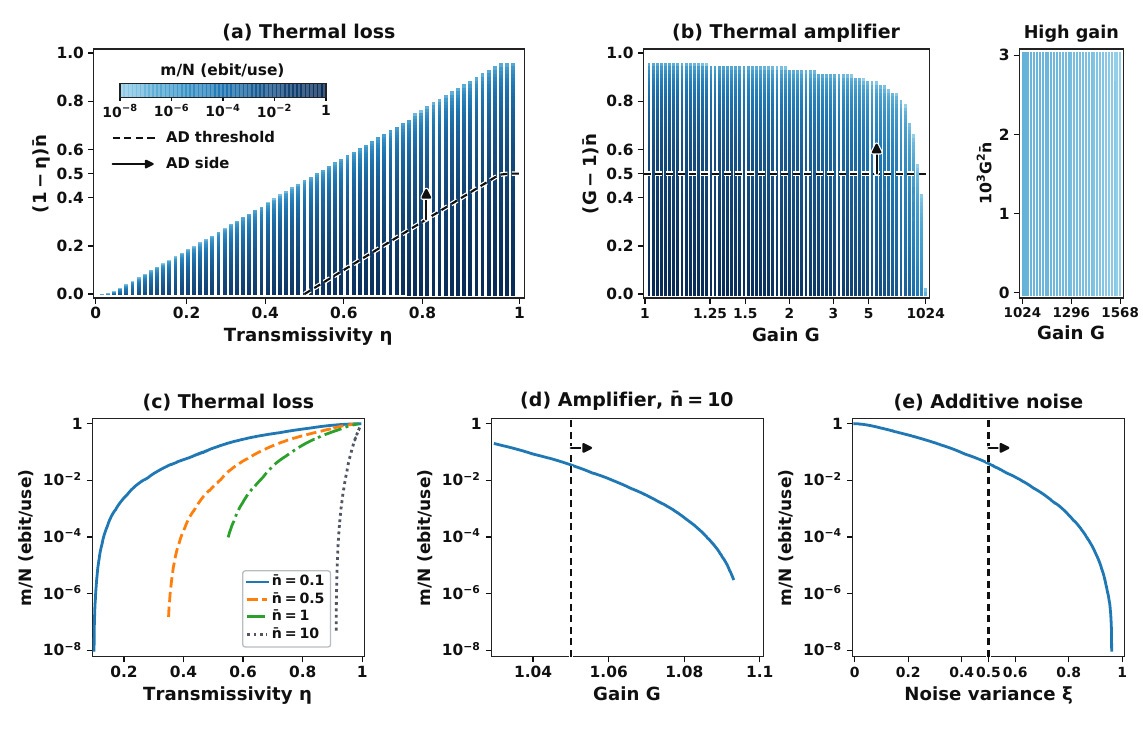}
\caption{Finite-blocklength entanglement delivery at $N=10^8$, with the same error criterion, photon budgets, column spacing, and color scale as in Fig.~\ref{fig:sm7}. The amplifier inset uses $10^3G^2\bar n$ vertically. Blank areas do not imply zero capacity.}
\label{fig:sm8}
\end{figure*}

This section supports Table~I and the finite-blocklength results in the main Letter.
At each channel and blocklength $N\in\{10^7,10^8\}$, Alice and Bob fix an integer target $m$ before transmission without preshared entanglement.
The unconditional fidelity with $(\Phi^+)^{\otimes m}$ must reach at least $1-\varepsilon$ with $\varepsilon=10^{-3}$, charging unit infidelity to any abort.
Table~\ref{tab:sm3} summarizes the fraction of channels achieving positive delivery by channel family, and Figs.~\ref{fig:sm7}--\ref{fig:sm8} map the resulting rates across the parameter sweep.
Half of all sampled channels achieve positive delivery by $N=10^8$.
For the full antidegradability condition, beyond the early classification~\cite{Caruso2006Degradability}, apply the $k=2$ criterion of Ref.~\cite{Lami2019Extendibility}.
The Gaussian matrices have $\det X=\tau$ and $\sqrt{\det Y}=1-\tau+2v$.
Two-extendibility, equivalent to antidegradability, requires and suffices that $\sqrt{\det Y}\ge 1/2+|\tau-1/2|$.
In the physical domain, excluding entanglement-breaking channels leaves $\tau-1/2\le v<\tau$.
Here positive delivery reaches $88.0\%$ of samples at $N=10^7$ and $92.8\%$ at $N=10^8$.
Without preshared entanglement and with classical messages only from Alice to Bob, unconditional overlap with a single Bell pair is at most $3/4$ at any blocklength [Corollary~2 of Ref.~\cite{Kaur2021Unextendibility} with $M=2$].

In our primary parity-check protocol, each active flag selects one of four initial modes.
Mode $0$ twirls immediately, while mode $1$ twirls before a bilateral CNOT check within each flag and merges the $00$ and $11$ outcomes.
Mode $2$ checks raw inputs before twirling and merges the $00$ and $11$ outcomes, which is equivalent to mode $1$ for real X states.
Mode $3$ checks raw inputs first and keeps the $00$ and $11$ outcomes separate before twirling.
Each retained ensemble undergoes $k\in\{0,\dots,10\}$ sorted recurrence rounds.
It then enters either direct decoding with $q=0$ or a parity tree on $L=2^q$ pairs with $1\le q\le 4$ with XOR pairing depth $T\in\{0,2\}$, synchronized across $d_c=1+(T+1)(2^{q_{\max}}-1)$ compression stages.

\emph{Compression and decoding.}---Fix an integer margin $a\ge1$, and set $0<\gamma\le1$, $\alpha=1/(1+\gamma)$, $D=2^\gamma$, and $\mc{L}(u)=(\sum_i u_i^\alpha)^{1+\gamma}$.
Write $p_{xz}$ for the Bell probabilities of one terminal ensemble, with bit label $x$ and phase label $z$.
A bilateral computational-basis parity measurement with mask $h$ reveals $h\cdot x$.
After $r$ independent masks on $n$ pairs, local elimination leaves $n'=n-r$ pairs.
Phase strings differing by a measured row agree up to a global phase on the measured subspace.

At each compression stage, choose a product law $Q$ covering the pending bit vector $y$, conditional on the public history.
Query fresh independent uniform binary rows on $y$ until the first candidate $y'$ agrees at length $\ell(y')=\lceil-\log_2Q(y')+a\rceil$, breaking ties deterministically.
Each wrong candidate matches with probability $2^{-\ell(y')}$, so a union bound over the first wrong stage costs at most $d_c2^{-a}$.
Along the ideal path with $B_d$ direct readouts, the rank obeys $r\le B_d-\sum_\ell\log_2Q_\ell(y_\ell)+d_c(a+1)$.
For $n'\ge m\ge1$, a uniform rank-$(n'-m)$ stabilizer has collision probability $(2^{n'+m}-1)/(2^{2n'}-1)\le2^{m-n'}$ for distinct error labels by symplectic symmetry.
Raising the collision union bound to power $\gamma$ and averaging over the conditional error law $P$ gives $2^{\gamma(m-n+r)}\mc{L}(P)$.
Because this quantity exceeds $1$ whenever $n'<m$, it automatically covers aborts.

\emph{Binary queries.}---Extract the common factor $2^{\gamma[m+d_c(a+1)]}$, charging $D^{-1}$ per input pair, $D$ per direct mask, and $Q(y)^{-\gamma}$ per compressed answer.
For continuation costs $(A,B)$ without a direct mask and $(U,V)$ with one, compression uses probabilities proportional to $(A^\alpha,B^\alpha)$.
This gives $C_0=\min\{\mc{L}(A,B),D(U+V)\}$ and $f_0=1$.
For depth $t>0$, pair queries of the same public type and compress their XOR.
An odd XOR requires a direct readout of one representative, giving $S=D(UB+VA)$.
An even XOR leaves a common bit with depth-$(t-1)$ result $(C',f')$ on $(A^2,B^2,UA,VB)$.
Set $C_t=\min\{C_0,\sqrt{\mc{L}(S,C')}\}$, with $f_t=(C_t/C_0)f'$ when pairing strictly lowers the cost and $f_t=1$ otherwise. Impossible outcomes take $(C_t,f_t)=(0,1)$.
Then $C_0^{j-2u}\mc{L}(S,C')^u/f'\le C_t^j/f_t$ holds for $j$ queries and $u=\lfloor j/2\rfloor$ pairs.

\emph{Parity tree.}---Let $F_h(e)$ describe a free height-$h$ block of known bit parity $e$, and let $B_h(i,j)$ describe $i$ even and $j$ odd blocks linked by one direct mask.
Initialize $F_0(e)=\mc{L}(p_{e0},p_{e1})$ and $B_h(0,0)=1$.
For $i+j>0$, fix $x=0^i1^j$, set $w_x(z)=\prod_\ell p_{x_\ell z_\ell}$, and define
\begin{equation}\label{eq:sm_leaf}
 B_0(i,j)=\mc{L}\bigl(\{w_x(z)+w_x(\bar z)\}_{z:z_1=0}\bigr),
\end{equation}
where $\bar z$ is the bitwise complement.
For each $h=1,\ldots,q$, write $u_0=F_{h-1}(0)$, $u_1=F_{h-1}(1)$, $b_0=B_{h-1}(1,0)$, and $b_1=B_{h-1}(0,1)$.
Then $F_h(0)=C_T(u_0^2,u_1^2,b_0u_0,b_1u_1)$ and $F_h(1)=D(b_0u_1+b_1u_0)$.
For linked blocks, process odd parents first; with $E=E_{u-1}$ for $u\ge1$,
\[
\begin{aligned}
 E_0(i,j)&=B_{h-1}(i,j),\\
 E_u(i,j)&=C_T\bigl(E(i+2,j),E(i,j+2),\\
 &\hspace{3.6em} b_0 E(i+1,j),b_1 E(i,j+1)\bigr),\\
 B_h(i,j)&=D^j\sum_{\ell=0}^j\binom{j}{\ell} b_0^\ell b_1^{j-\ell}E_i(j-\ell,\ell).
\end{aligned}
\]
The compressed root cost $V_c=\mc{L}(F_q(0),F_q(1))$ and direct root cost $V_d=D[B_q(1,0)+B_q(0,1)]$ give per-pair cost $c=D^{-1}\min\{V_c,V_d\}^{1/L}$.

\emph{Finite pools and integer target.}---Process roots together, then heights $h=q,\ldots,1$, setting $K_h=2^{q-h}$ and processing $u=K_h,\ldots,1$ after odd parents.
Let $J_{\mathrm{tree}}$ be the product of $f_T$ once per linked state $(h,u,i,j)$ with $1\le u\le K_h$ and $i+j\le 2(K_h-u)$, including the free even state when $V_c\le V_d$.
Discarding incomplete blocks gives $J=J_{\mathrm{tree}}c^{L-1}$.
Direct decoding with $q=0$ uses $c=D^{-1}\mc{L}((p_{xz})_{x,z})$ and $J=1$, and any branch with $c\ge1$ is discarded with $(c,J)=(1,1)$.
Each two-to-one round propagates backward via $c'=\sqrt{1-\sum_i p_i(1-c_i)}$ and $J'=c'\prod_i J_i$.
At the optical input, $W=1-\sum_f p_f(1-c_f)$ and $H=\prod_f J_f$ yield Eq.~(12) of the End Matter.
For $d_c2^{-a}<\varepsilon$, setting $R_\varepsilon=-N\ln W+\ln H+\ln(\varepsilon-d_c2^{-a})$ gives
\begin{equation}\label{eq:sm_mtarget}
 m=\max\left\{0,\left\lfloor \frac{R_\varepsilon}{\gamma\ln 2}-d_c(a+1) \right\rfloor\right\},
\end{equation}
and otherwise the protocol delivers zero pairs.

\emph{Alternative finite-blocklength protocols.}---At each channel and blocklength $N$, only one protocol is executed.
The primary parity-tree protocol accounts for nearly $80\%$ of all positive finite-blocklength targets.
The remaining positive cases use the identity channel, simpler parity trees without XOR pairing at $q_*\le 3$ and $d_c=q_*+1$, direct stabilizer decoding, one-way Petz decoding, or independent per-flag quotas.
For the Petz code with $d_c=0$, fix one direction $X\to Y$ and $0<\gamma<1$, with terminal factors $c(\rho)=\operatorname{Tr}[\rho^{1-\gamma}(I_X\otimes\rho_Y)^\gamma]$ and $J=1$.
Conditioned on the public record, write $\rho=\bigotimes_i\rho_i$, $d=\dim X$, $S=I_X\otimes\rho_Y$ and $\ell=2^m$.
For $2\le\ell\le d$, Theorem~3.1 of Ref.~\cite{CanWilde2026} bounds infidelity by the binary testing error for $\rho$ and $B=(d\ell-1)(dS-\rho)/(d^2-1)\le\ell S$.
The trace inequality~\cite{Audenaert2007} and operator monotonicity bound this error by $\operatorname{Tr}(\rho^{1-\gamma}B^\gamma)\le\ell^\gamma\prod_i c(\rho_i)$.
For $\ell>d$ this last bound covers unit abort cost since $\rho\le dS$ implies $\prod_i c(\rho_i)\ge d^{-\gamma}$.
Independent-quota protocols fix predetermined flag and success-count quotas with a union bound on shortfalls and terminal errors, without pooling fractional remainders.

\begin{table*}[tbp]
\caption{Fraction of sampled channels achieving a positive finite-blocklength target at $\varepsilon=10^{-3}$ under $N_s=3.2$ and $P=10$. The final row restricts the sweep to antidegradable channels satisfying $\tau-1/2\le v<\tau$.}
\label{tab:sm3}
\begin{ruledtabular}
\begin{tabular}{lcc}
 & \multicolumn{2}{c}{Positive-delivery fraction} \\
\cline{2-3}
Channel family & $N=10^7$ & $N=10^8$ \\
\colrule
Thermal loss & $93.3\%$ & $95.6\%$ \\
Thermal amplifier & $16.1\%$ & $21.5\%$ \\
Additive noise & $94.5\%$ & $96.4\%$ \\
All sampled channels & $45.9\%$ & $50.0\%$ \\
Antidegradable subset & $88.0\%$ & $92.8\%$ \\
\end{tabular}
\end{ruledtabular}
\end{table*}

\section*{S7. Fivefold Regional Bounds and Multiplier Extension}

\begin{table*}[tb]
\caption{Regional verification constants for Table~II of the End Matter. Columns~3--5 give the guaranteed acceptance probability $p_*$ and the parameters $x$ and $y$ of the common Bell-diagonal input state. Lower bounds use $A_*$ rounded down and $B_*$ rounded up, while the arm~I upper bound uses $\mu_*$ rounded up. Entries are displayed to four significant figures; exact rational values are used in the interval verification.}
\label{tab:sm4}
\begin{ruledtabular}
\begin{tabular}{llcccccc}
Channel family & Arm & $p_*$ & $x$ & $y$ & $A_*$ & $B_*$ & $\mu_*$ \\
\colrule
Thermal loss & I & $0.7822$ & $0.5106$ & $0.2018$ & $2.223\times 10^{-7}$ & $10.29$ & $6.294\times 10^{-4}$ \\
 & R & $0.2069$ & $0.6582$ & $0.1549$ & $3.392\times 10^{-3}$ & $638.0$ & \textemdash \\
Thermal amplifier & I & $0.5717$ & $0.5101$ & $0.1909$ & $1.156\times 10^{-7}$ & $10.22$ & $1.765\times 10^{-4}$ \\
 & R & $0.1766$ & $0.6115$ & $0.1712$ & $9.008\times 10^{-4}$ & $1276$ & \textemdash \\
Additive noise & I & $0.6014$ & $0.5099$ & $0.1931$ & $1.147\times 10^{-7}$ & $10.21$ & $2.019\times 10^{-4}$ \\
 & R & $0.1853$ & $0.6147$ & $0.1702$ & $1.032\times 10^{-3}$ & $1276$ & \textemdash \\
\end{tabular}
\end{ruledtabular}
\end{table*}

This section supports Fig.~2, Eq.~(9), and Table~II of the End Matter, and proves an arbitrary multiplier extension.
On each closed region, Alice prepares the single-photon probe $\ket{\psi_Y}=(\sqrt{Y}\ket{00}+\ket{11})/\sqrt{1+Y}$ with $Y>0$, which has mean photon number $1/(1+Y)<1$ and peak $1$.
Bob projects onto the four two-dimensional subspaces $\{\ket{j},\ket{j+1}\}$ for $j\in\{0,2,4,6\}$ and erases all other outcomes.
Write $g=1+v$, $a=g-\tau$, and $\lambda=v/g$.
For $v>0$, each unnormalized flag state has diagonals $(A,B,D,E)$ and sole coherence $W$ given by
\begin{equation}\label{eq:sm_probe}
\begin{aligned}(A,B,D,E,W)&=\frac{\lambda^j}{g(1+Y)}\biggl(Y,\,\frac{Yv}{g},\,\frac{a+j\tau/v}{g},\\ &\qquad\frac{av+(j+1)\tau}{g^2},\,\frac{\sqrt{Y\tau(j+1)}}{g}\biggr),\end{aligned}
\end{equation}
with $p_j=A+B+D+E$.
For $v=0$, only $j=0$ occurs with $(A,B,D,E,W)=(Y,0,1-\tau,\tau,\sqrt{Y\tau})/(1+Y)$.
Canonical Bell weights satisfy $F_j>1/2$ if and only if $2W>B+D$.
For each $F_j>1/2$, set the largest Bell weight to $1/2$ and redistribute the remaining half proportionally (arbitrarily if $F_j=1$). Leaving all other flags unchanged gives a separable reference with per-use divergence $\mu(Y)=\sum_{F_j>1/2}p_j[1-h_2(F_j)]$~\cite{Vedral1997Bell,Vedral1998}.
Running the same protocol on its $N$-fold product gives a separable output, which passes the $m$-pair projection with probability at most $2^{-m}$.
Binary data processing implies $N\mu(Y)\ge(1-\varepsilon)m-h_2(\varepsilon)$, so $M_{\mathrm{I}}(N,\varepsilon;\Theta)\le\lfloor[N\mu(Y)+h_2(\varepsilon)]/(1-\varepsilon)\rfloor$.

Each closed region fixes one optical configuration and one arm~R filter, with endpoints and probe biases $Y$ listed in Table~II of the End Matter.
Centered at $(\tau_0,v_0)=(0.73,0.27)$, $(1.058,0.638)$, and $(1,0.58)$ with $g_0=1+v_0$, arm~R fixes diagonal filters $K_A^\dagger K_A=\operatorname{diag}(1,Yg_0/(15/16)^2)$ and $K_B^\dagger K_B=\operatorname{diag}(\tau_0(19/16)^2/g_0,1)$.
Each varying coordinate is partitioned into $32$ closed intervals, forming closed antidegradable subcells across the three regions.
On every subcell, rigorous rational interval arithmetic verifies $p\ge p_*$ and the three majorization prefix sums $C_i\ge x+(i-1)y$ for $i=1,2,3$ on $j=0$.
Thin the accepted events to probability $p_*$. By majorization~\cite{Nielsen1999Majorization}, the common vector $(x,y,y,1-x-2y)$ in Table~\ref{tab:sm4} is a convex mixture of permutations of the actual Bell weights.
Local Clifford operations implement these permutations~\cite{Dehaene2003BellPermutations}.
The four-flag converse $\mu\le\mu_*$ uses the first five terms of $1-h_2((1+u)/2)=(\ln 2)^{-1}\sum_{r\ge 1}u^{2r}/[2r(2r-1)]$ plus the remainder bound $u^{12}/[132(1-u^2)\ln 2]$.
Backward recurrence in exact rational arithmetic yields the directed rounding constants $(A_*,B_*,\mu_*)$ in Table~\ref{tab:sm4}.
Arm~I uses $12$ rounds with $\gamma=1$.
Arm~R uses $3$ rounds with $\gamma=1/64$ for thermal loss, and $4$ rounds with $\gamma=1/128$ for the thermal-amplifier and additive-noise regions.
At $\varepsilon=10^{-3}$, both $NA_{*,\mathrm{I}}\ge B_{*,\mathrm{I}}+1$ and $N[(1-\varepsilon)A_{*,\mathrm{R}}-5\mu_*]\ge(1-\varepsilon)B_{*,\mathrm{R}}+5h_2(\varepsilon)+1-\varepsilon$ hold at $N=10^8$ and have increasing left-hand sides, establishing Eq.~(9) for every integer $N\ge 10^8$.
For each real X state, write $T=\mc{T}(\rho)=(\rho+V\rho V)/2$ with $V=X\otimes X$ and let $\rho_t=T+t(\rho-T)$.
Data processing on the binary mixing weights gives $D(\rho_t\|T)\le1-h_2((1+t)/2)\le500t^2/[693(1-t^2)]$.
For the Bell-diagonal reference $\sigma$, $D(\rho_t\|\sigma)=D(\rho_t\|T)+D(T\|\sigma)$.
Adding this cost to $\mu_*$ preserves fivefold separation for retained Bell-basis coherence fractions $t$ up to $0.0069$, $0.00095$ and $0.0013$ for loss, amplification and additive noise, respectively.

Finally, we establish an arbitrary multiplier extension for any fixed channel $\Phi=\mc{G}_{\tau,v}$ that is neither the identity nor entanglement breaking.
The bound holds for any multiplier $K\ge 1$ and any error $\varepsilon\in(0,1/2)$, with the probe bias $Y$ chosen as a function of $(\Phi,K,\varepsilon)$ rather than fixed across a region.
For $v>0$, set $r_0=v/\tau$, $c_0=ar_0$, $D_0=\sqrt{1-c_0}$, and $x=v\sqrt{Y/\tau}=\sqrt{7}+D_0-\delta$ with small $\delta>0$.
Only $j=6$ then remains entangled after twirling, giving excess $u_0=\Theta(\delta)$ and $\mu(Y)=\Theta(\delta^2)$.
For pure loss $v=0$, choosing $Y=(1-\tau)^2(1+\delta)^2/(4\tau)$ at $j=0$ yields the same $\mu(Y)=\Theta(\delta^2)$ scaling.
On arm~R, filtering $j=0$ with squared diagonal entries $(\min(1,1/(gY)),\min(1,gY))$ and $(\tau/g,1)$ succeeds jointly with selecting $j=0$ with probability $p=\min(1,gY)\tau H_0/[(1+Y)g^3]$, where $H_0=2+r_0+a+c_0$.
The normalized conditional state is independent of $Y$ and has leading Bell excess
\begin{equation}\label{eq:sm_fmax_fix}
\begin{aligned}2F_{\max}-1&=\frac{(1+\tau)(1-r_0)}{H_0},\\
F_{\max}-\frac{1}{2}&=\frac{(1+\tau)(1-r_0)}{2H_0}>0.\end{aligned}
\end{equation}
In either construction $Y$ has a finite positive limit as $\delta\downarrow0$ for the fixed nonidentity channel. Hence $p$ is bounded away from zero for sufficiently small $\delta$.
The common filtered state is distillable~\cite{Horodecki1997Distill}, giving arm~R a uniform positive rate $d$. Arm~I also has positive rate for each such $\delta>0$, since a positive-probability flag has $F_j>1/2$.
Choosing $\delta$ such that $K\mu(Y)/(1-\varepsilon)<d$ gives $0<M_{\mathrm{I}}(N,\varepsilon;\Theta)<M_{\mathrm{R}}(N,\varepsilon;\Theta)/K$ for all sufficiently large $N$.

At the identity channel $(\tau,v)=(1,0)$, take $Y=(1-p)/p$ with $\log_2(1/p)>8K/(1-\varepsilon)$, so $\mu\le 4p$ for small $p$.
On arm~R, projection onto a fixed excitation number $k$ yields a maximally entangled state of rank $\binom{N}{k}$.
For $k/N$ in a small neighborhood of $p$, Stirling's formula gives $\log_2\binom{N}{k}\ge Nh_2(p)/2$ for all sufficiently large $N$.
Since $2^{\lfloor Nh_2(p)/2\rfloor}\le\binom{N}{k}$, pure-state majorization~\cite{Nielsen1999Majorization} gives a deterministic conversion to $\lfloor Nh_2(p)/2\rfloor$ Bell pairs on this event.
Its complement has vanishing probability and is charged as an abort, completing the arbitrary-$K$ separation.

\bibliography{refs}